\RequirePackage[T1]{fontenc}
\documentclass[showkeys,showpacs,superscriptaddress,nofootinbib,longbibliography,preprintnumbers,12pt]{article}

\usepackage{authblk}

\usepackage{times}

\usepackage[utf8]{inputenc}
\usepackage{amsmath}
\usepackage{amssymb}
\usepackage{mathtools}
\numberwithin{equation}{section}
\usepackage{slashed}
\usepackage{braket}
\usepackage[svgnames]{xcolor}

\usepackage[colorlinks,citecolor=DarkGreen,linkcolor=FireBrick,linktocpage,pagebackref]{hyperref}
\usepackage{cite}

\usepackage{caption}

\usepackage{times}

\usepackage[utf8]{inputenc}

\usepackage{here}
\usepackage[normalem]{ulem}

\usepackage{url}

\usepackage{dsfont}

\usepackage[top=30truemm,bottom=30truemm,left=25truemm,right=25truemm]{geometry}

\usepackage{spectralsequences}
\usepackage{tikz}
\usetikzlibrary{intersections}
\usetikzlibrary{calc}

\usepackage{xcolor}

\newcommand{\abs}[1]{\left|#1\right|}

\usepackage{tikz-cd}

\usepackage{slashed}

\usepackage{amsthm}
\usepackage{thmtools}
\usepackage{blindtext}
\usepackage{braket}

\declaretheoremstyle[
       shaded={bgcolor=\color{rgb}{0.9,0.9,0.9}}  
]{theorem}

\declaretheoremstyle[
       shaded={bgcolor=\color{rgb}{0.9,0.9,0.9}}
]{question}

\declaretheoremstyle[
       shaded={bgcolor=\color{rgb}{0.9,0.9,0.9}}  
]{remark}

\declaretheoremstyle[
       shaded={bgcolor=\color{rgb}{0.9,0.9,0.9}}  
]{proposition}

\declaretheoremstyle[
       shaded={bgcolor=\color{rgb}{0.9,0.9,0.9}}  
]{definition}

\declaretheoremstyle[
       shaded={bgcolor=\color{rgb}{0.9,0.9,0.9}}  
]{assumption}

\declaretheoremstyle[
       shaded={bgcolor=\color{rgb}{0.9,0.9,0.9}}  
]{conjecture}

\declaretheoremstyle[
       shaded={bgcolor=\color{rgb}{0.9,0.9,0.9}}  
]{corrorary}

\declaretheoremstyle[
       shaded={bgcolor=\color{rgb}{0.9,0.9,0.9}}  
]{axiom}

\declaretheoremstyle[
       shaded={bgcolor=\color{rgb}{0.9,0.9,0.9}}  
]{lemma}

\usepackage{mathrsfs}
\usepackage{amsmath,amssymb}

\usepackage{esvect}

\usepackage{adjustbox}

\usepackage[status=draft,inline,nomargin]{fixme}
\fxusetheme{color}
\FXRegisterAuthor{shu}{shuenv}{\color{red}Shu}

\usetikzlibrary{decorations.pathmorphing,shapes}
\newcounter{sarrow}

\usepackage{xurl}

\begin{document}

\title{On Parameterized Families of Critical Lattice Systems}  

\author[1]{Shuhei Ohyama}
\author[1]{Akira Furusaki}

\date{}

\affil[1]{RIKEN Center for Emergent Matter Science, Wako, Saitama, 351-0198, Japan}

\maketitle

\begin{abstract}
The topological classification of parameterized families of Hamiltonians has so far been studied mainly in gapped quantum systems, where their nontriviality can be detected by Berry phases and their many-body generalization, higher Berry phases.
In this work, we extend this perspective to critical systems and construct topologically nontrivial families of gapless Hamiltonians with a fixed infrared conformal field theory.
Our construction starts from a critical lattice model with a continuous onsite symmetry $G$.
Using symmetry interpolation, we construct a $\Sigma G$-parameterized family of critical Hamiltonians.
We then introduce a spatial texture along the suspension direction, which converts the bulk family into a $G$-parameterized family of conformal defects in the infrared theory.
To diagnose the topology of the original bulk family, we define higher Berry phases for the family of conformal defects as a natural generalization of the higher Berry phase for conformal boundary conditions.
A nontrivial higher Berry invariant provides a diagnostic of the nontriviality of the original gapless family.
We first present a prototypical example of a family of gapless systems based on the critical Ising model and explain its nontriviality in terms of a defect pumping phenomenon.
We then illustrate general framework with the antiferromagnetic Heisenberg spin chain, for which symmetry interpolation produces an $S^{4}$-family whose infrared theory is the $SU(2)_1$ WZW model.
We explicitly construct the corresponding $SU(2)$-family of conformal defects and show that its higher Berry phase is nontrivial.
Our results provide a framework for probing the topology of gapless families through the topological data carried by their infrared defects.
\end{abstract}

\setcounter{tocdepth}{3}
\tableofcontents

\section{Introduction}
\label{sec: introduction}

\paragraph{Introduction}


Studies of topological phases of matter have focused primarily on gapped quantum systems, including symmetry-protected topological (SPT) phases \cite{Gu:2009dr, Pollmann:2009mhk, Pollmann:2009ryx, Chen:2010zpc, Chen:2011hnt, Chen:2011bcp, Chen:2011pg, Schuch:2011niz,Schnyder:2008tya,Kitaev:2009mg,Ryu:2010zza,Fidkowski:2009dba,Kapustin:2014tfa,Kapustin:2014dxa,Freed:2016rqq} and topologically ordered phases \cite{Wen:1989iv,Wen:1990zza,Kitaev:2005hzj,Levin:2004mi}.
In recent years, however, it has become clear that gapless quantum systems can also exhibit nontrivial topological properties, such as symmetry-protected edge modes\cite{Kestner:2011psh,Fidkowski:2011mzm,Ruhman:2011,Cheng:2011mes,Sau:2011anc,Kraus:2013arq,Ruhman:2014,Iemini:2015tha,Lang:2015,Keselman:2015,Kainaris:2015}.
Motivated by these developments, several frameworks have been proposed to understand the interplay between symmetry and topology in gapless systems \cite{Scaffidi:2017,Parker:2017,Jiang:2017,Thorngren:2020wet,Wen:2022tkg,Li:2022jbf,Li:2023knf,Wen:2023otf,Bhardwaj:2024qrf,Wen:2024qsg,Wen:2025thg,Verresen:2017critical,Verresen:2019igf,Cheng:2020rpl,Yu:2021rng,Mondal:2023}.
As a general framework for studying symmetries and their associated topological data, SymTFT has found applications in the classification of gapless SPT phases\cite{Wen:2023otf,Bhardwaj:2024qrf,Wen:2024qsg,Wen:2025thg}.
A complementary perspective is provided by symmetry-enriched criticality (SEC), where one fixes a particular IR CFT together with a symmetry group $G$ and classifies the possible $G$-symmetry actions on local and non-local operators and defects in the CFT.
The SEC classification has been worked out in several examples, including the Ising CFT\cite{Verresen:2017critical,Verresen:2019igf,Cheng:2020rpl,Yu:2021rng,Mondal:2023} .
Despite these developments, most previous studies have focused on classifying symmetry realizations in individual gapless theories or at individual critical points, and much less is understood about the topology that can arise in continuous families of Hamiltonians realizing the same IR CFT.
In this paper, we address this question by asking what kinds of topological invariants can be defined for parameterized families of gapless Hamiltonians with a fixed IR 2d CFT.\footnote{
       In high-energy physics, a continuous family of conformal field theories connected by exactly marginal deformations is known as a conformal manifold, on which geometric structures such as the Zamolodchikov metric can be defined\cite{Zamolodchikov:1986gt,Seiberg:1988pf,Kutasov:1988xb}.
       The families of gapless systems considered in this paper, however, correspond to those studied in the context of SEC: we fix the IR CFT and consider the moduli space of its lattice realizations.
       In this sense, the space considered here is different from a conformal manifold.
}


This question can be viewed as a natural generalization of the well-established theory of topological families in gapped systems.
We therefore begin by briefly reviewing the topology of families in gapped phases\cite{Kitaev2019UTA,Kapustin:2020eby,Hsin:2020cgg}.
As the simplest example, consider an $S^2$-family of quantum mechanical systems,
\begin{equation}
       H_{1}(\vec{n}) = -\vec{n} \cdot \vec{\sigma},\qquad \vec{n}\in S^{2}.
\end{equation}
For each $\vec{n}$, the Hamiltonian has a unique gapped ground state, yet the family as a whole cannot be continuously deformed into a constant family, e.g. $H_{0}(\vec{n}) = -\sigma^{z}$.
Indeed, the first Chern class of the ground-state line bundle defines a nontrivial element of
\begin{equation}\label{eq: 0+1d family classification}
       \mathrm{H}^{2}(S^{2},\mathbb{Z})\cong \mathbb{Z}
\end{equation}
and detects the nontrivial topology of the family.
To generalize this perspective, let us formally denote by $M(T)$ the space of microscopic theories that realize a fixed IR theory $T$.\footnote{
       In the example above, $T$ corresponds to a $0+1$-dimensional TQFT whose state space is one-dimensional.
       Such a theory is referred to as an invertible TQFT in 0+1d.
       Giving a rigorous definition of $M(T)$ is itself a highly nontrivial problem, and we will not attempt to address it here.
       In what follows, rather than constructing $M(T)$ rigorously, we use it as a conceptual device for describing the homotopy-theoretic aspects of the classification of families of theories.
}
A family parameterized by a parameter space $X$ can then be viewed as a map
\begin{equation}
       X\longrightarrow M(T)
\end{equation}
and its homotopy-theoretic information is characterized by the homotopy class of the corresponding map.\footnote{
       Let us again consider the example of an invertible TQFT in 0+1d discussed above.
       In this case, specifying a theory amounts to choosing a one-dimensional subspace of the Hilbert space, and the moduli space of theories is known to be given by $\mathbb{C}P^{\infty}\simeq K(\mathbb{Z};2)$.
       The classification of $S^{2}$-families is therefore given by
       \begin{equation}
              \left[S^{2},K(\mathbb{Z};2)\right] \cong \mathrm{H}^{2}(S^{2},\mathbb{Z})\cong \mathbb{Z}
       \end{equation}
       where $K(\mathbb{Z};2)$ is the second Eilenberg-MacLane space associated with $\mathbb{Z}$.
       This is consistent with Eq.~\eqref{eq: 0+1d family classification}.
}
For gapped systems, the Berry phase and its many-body generalization, the higher Berry phase, provide topological invariants that can detect such nontrivial families\cite{Kitaev2019UTA,Hsin:2020cgg,Kapustin:2020eby,Wen:2021gwc,Ohyama:2023suc,OR23,Qi:2023ysw,Spiegel:2023lhv,shiozaki2023higher,Ohyama:2024jsg,Ohyama:2024ytt,Sommer:2024dtb,Sommer:2024lzp,Liu:2024ulq,Artymowicz:2023erv,Geiko:2024cra,Spiegel:2025ugu,Shiozaki:2025pyo,Heinsdorf:2026fok,Singam:2026etw,McRoberts:2026iau,Ando:2026fib}.
From this viewpoint, $G$-symmetry-protected phases and $G$-symmetric Thouless pumps can also be understood systematic way:
Namely, the classification of $G$-SPT phases is given by setting the parameter space to be $BG$, while that of $G$-symmetric Thouless pumps is given by setting the parameter space to be $BG\times S^{1}$ \cite{Hsin:2020cgg}.\footnote{
        Here, $BG$ denotes the classifying space of group $G$.
        The relevant operations from algebraic topology will be defined in Sec.~\ref{sec: Heisenberg family}.
}
Thus, topological invariants for families provide a unified framework for understanding such topological phenomena.
Existing formulations of the Berry phase and higher Berry phase, however, rely essentially on the presence of a bulk gap and therefore cannot be directly applied to gapless systems.


A clue to overcoming this difficulty comes from focusing not on the bulk family itself, but on interfaces or defects constructed from it.
A recent study proposed a way to diagnose SEC using interfaces and showed that, when two SECs differ in the $G$-charge assignments of local or non-local operators, any $G$-preserving interface between them must be non-invertible in the IR\cite{Prembabu:2025qvi}.\footnote{
       Here, by charge assignment we mean the specification of the $G$-symmetry action on the local and non-local operators of the underlying CFT.
       Having the same charge assignment is a necessary condition for two theories to represent the same SEC, but it is not sufficient.
}
This result suggests that some of the topological information carried by a gapless bulk is encoded in its interfaces.
In fact, an analogous construction is familiar in gapped systems, where the topology of a family can be transferred to a defect \cite{Kitaev2013SCGP,Gaiotto:2017zba}.
For example, suppose we have an $S^1$-family of $1+1$-dimensional gapped systems
\begin{equation}
       H(\theta)=\sum_{j} h_{j}(\theta),\qquad H(0)=H(2\pi).
\end{equation}
For this family, we construct an inhomogeneous Hamiltonian $H^{\mathrm{text.}}(\theta)$ satisfying the following conditions:
\begin{itemize}
       \item The local terms of $H^{\mathrm{text.}}(\theta)$ coincide with those of $H(0)$ for all sufficiently negative sites $j$, and with those of $H(\theta)$ for all sufficiently positive sites $j$.
       \item We add local terms with finite support around the site $0$ that depend continuously on $\theta$, so that $H^{\mathrm{text.}}(\theta)$ is gapped for every $\theta$.
\end{itemize}
We call such a Hamiltonian a textured Hamiltonian.
Because of the periodicity $H(0)=H(2\pi)$, $H^{\mathrm{text.}}(\theta=2\pi)$ becomes homogeneous everywhere except near the site $0$.
Therefore, in the IR, $H^{\mathrm{text.}}(\theta=2\pi)$ is described by a system with a defect inserted at $x=0$.
In what follows, we refer to this process as the pumping of the defect.
Moreover, this defect is invertible, since introducing a texture in the opposite direction produces the inverse defect.
In this way, one can associate a loop in the space of theories with a codimension-one invertible defect of the theory.
Furthermore, the same idea extends to families with higher-dimensional parameter spaces.
For example, an $S^{2}$-family of a gapped theory can be characterized by an $S^{1}$-family of invertible topological defects.\footnote{
       More generally, by appropriately categorifying the group of invertible topological defects, one can construct a classifying space for the theory and thereby define invariants of families over a general parameter space $X$ \cite{Inamura:2024jke}.
}
This suggests a more general texture-based construction that transfers the topological information of a bulk family to a defect family in one lower dimension.
The central idea of this paper is to extend this construction to gapless systems.


To implement this idea, we need a topological invariant for the resulting family of conformal defects.
Recently, a higher Berry phase has been proposed for parameterized families of conformal boundary conditions of 2d CFTs, and it turns out that an $X$-family of a conformal boundary conditions can carry a higher Berry invariant valued in $\mathrm{H}^{3}(X,\mathbb Z)$\cite{Choi:2025ebk,Wen:2025xka}.\footnote{
       See \cite{Choi:2026ljv,Lo:2026sum,Harder:2026csj} for more recent developments on the higher Berry phase of conformal boundary conditions and defects.
}
Since a conformal defect can be viewed as a conformal boundary condition of the doubled CFT through the folding trick, we can extend this construction to parameterized conformal defects and define higher Berry phases for conformal defects.
This allows us to detect the nontriviality of a defect family through the topological invariant.

Combining the interface-based approach with the higher Berry phase naturally leads to the following picture.
Let us fix a CFT and consider an $X$-family of Hamiltonians whose IR theories are described by this CFT.
Suppose that the parameter space $X$ satisfies $X\simeq \Sigma Y$ for some space $Y$.\footnote{
        Here, $\Sigma Y$ denotes the suspension of $Y$.
        The relevant operations from algebraic topology will be defined in Sec.~\ref{sec: Heisenberg family}.
}
By constructing a textured Hamiltonian along the suspension direction, one obtains a $Y$-family of codimension-one defects in the IR.
If a higher Berry phase of this $Y$-family is nontrivial, then the original $X$-family is also topologically nontrivial.
In particular, since the higher Berry phase takes values in $\mathrm{H}^{3}(Y,\mathbb{Z})$, it is natural to interpret a nontrivial higher Berry phase of the defect family as originating from nontrivial topology of the original $X$-family characterized by
\begin{equation}
       \mathrm{H}^{4}(X,\mathbb{Z})
\end{equation}
which appears, in this case, as the higher Berry phase of the defect family through the suspension isomorphism
\begin{equation}
       \mathrm{H}^{4}(X,\mathbb{Z})\cong \mathrm{H}^{3}(Y,\mathbb{Z}).
\end{equation}
Thus, even in the absence of a bulk gap, its topological information may be detected indirectly by converting a family of gapless systems into a family of defects by introducing a spatial texture.


This raises the question of whether one can systematically construct gapless families that realize such nontrivial defect invariants.
To address this question, we construct parameterized families from gapless lattice models with onsite $G$ symmetry described by a CFT in the IR.
Starting from an onsite $G$-symmetric Hamiltonian, we first propose a general construction of a $BG$-parameterized family using symmetry interpolation.
Here, $G$ is taken to be a compact group, and in this paper we mainly focus on simply connected simple Lie groups.
Since $BG$ is generally infinite-dimensional, it is difficult to work with it directly.
To obtain a finite-dimensional parameter space while retaining the relevant topological structure, we therefore restrict the family to the suspension $\Sigma G$.
More precisely, we construct a map 
\begin{equation}
       \Sigma G\longrightarrow BG
\end{equation}
and restrict the $BG$-family to the image of this map.
By introducing a natural texture for this $\Sigma G$-family, we construct a $G$-parameterized family of invertible topological defects in the IR CFT.
We then evaluate the higher Berry phase of this defect family using the folding trick and show that its nontriviality implies that the original $\Sigma G$-family of critical systems is topologically nontrivial.\footnote{
       It is known that, using Kitaev's canonical construction, one can construct a family of lattice models parameterized by the suspension of $X$ starting from an $X$-family of lattice models\cite{Kitaev2013SCGP,Wen:2021gwc,Yao:2024ipk}.
       We note, however, that our construction of $\Sigma G$-family is different from such constructions.
}

To summarize, the key idea of our framework is to reveal the nontriviality of a family of gapless systems not by directly defining its higher Berry phase, but by constructing a family of defects whose nontriviality captures that of the gapless systems.
This framework provides a new perspective on the topological nature of gapless systems and shows how their topological information can be detected through the corresponding pumping of defects in the IR CFT.

\paragraph{Organization of the paper}

The organization of this paper is as follows.
In Sec.~\ref{sec: Ising family}, we first construct a family of Ising models as a prototypical example of a family of gapless systems and use it to demonstrate how its nontriviality can be detected.
This family is obtained simply by unitarily rotating the spins of the conventional critical Ising model about the transverse-field axis. Nevertheless, it already captures the essential structure needed for the generalization developed later.
Next, in Sec.~\ref{sec: Heisenberg family}, we apply symmetry interpolation to the $SU(2)$ symmetry of the antiferromagnetic Heisenberg spin chain and construct an $S^{4}$-family of theories described by the $SU(2)_1$ WZW model in the IR.
We then construct a textured Hamiltonian for this family and show that it gives rise to an $SU(2)$-family of codimension-1 defects in the IR.
Finally, we evaluate the higher Berry phase for this $SU(2)$-family and use its nontriviality to establish the nontriviality of the original $S^{4}$-family.
As a straightforward generalization of the Heisenberg case, we discuss the spin-$S$ Takhtajan-Babujian model and verify that the $S^{4}$-family of the spin-$S$ Takhtajan-Babujian model is also nontrivial.
In Sec.~\ref{sec: symmetry interpolation}, we develop a general theory of symmetry interpolation for onsite $G$-symmetric systems with a compact group $G$ and construct a $BG$-family of Hamiltonians.
Then, by constructing a map $\Sigma G \to BG$, we obtain a $\Sigma G$-family of Hamiltonians.
In Appendix~\ref{sec: alternative construction}, we provide an alternative demonstration of the nontriviality of the family of Ising models introduced in Sec.~\ref{sec: Ising family}.
In Appendix~\ref{sec: defect higher berry phase}, we review the formulation of the higher Berry phase for boundary conditions following \cite{Choi:2025ebk} and then generalize the construction to conformal defects.
In Appendix~\ref{sec: Smooth Interface in the Ising Model}, we explicitly construct a textured Hamiltonian for a family of Ising Hamiltonians that cannot be generated by unitary transformations.

\section{Ising family}
\label{sec: Ising family}

\paragraph{Family of Ising models}
Let $X_{j},Y_{j},Z_{j}$ be the Pauli matrices at site $j\in \mathbb{Z}$.
As a prototypical example, we consider the Hamiltonian
\begin{equation}\label{eq: Ising family}
       H(s,\theta) \coloneq -\frac{1+s}{2}\sum_{j} Z_{j}^{\theta}Z_{j+1}^{\theta}
       - \frac{1-s}{2}\sum_{j} Y_{j}^{\theta} Y_{j+1}^{\theta}
       - \sum_{j} X_{j},
\end{equation}
where $s\in[0,\infty)$ and $\theta\in[0,2\pi]$, and
\begin{equation}
    Z_{j}^{\theta}\coloneq
    e^{i\frac{\theta}{4}X_{j}}Z_{j}e^{-i\frac{\theta}{4}X_{j}},
    \qquad
    Y_{j}^{\theta}\coloneq
    e^{i\frac{\theta}{4}X_{j}}Y_{j}e^{-i\frac{\theta}{4}X_{j}}.
\end{equation}
We note that the operators $Z_{j}^{\theta}$ and $Y_{j}^{\theta}$ are not $2\pi$-periodic in $\theta$:
\begin{equation}
       Z_{j}^{\theta+2\pi} = -Z_{j}^{\theta},
       \qquad
       Y_{j}^{\theta+2\pi} = -Y_{j}^{\theta}.
\end{equation}
Nevertheless, the Hamiltonian itself is $2\pi$-periodic in $\theta$.
This follows from the fact that the Hamiltonian has a $\mathbb{Z}_{2}$ symmetry generated by $\prod_{j} X_{j}$.

\begin{figure}[t]
    \begin{minipage}[b]{0.5\columnwidth}
        \centering
        \begin{equation*}
        \adjincludegraphics[scale=1.25,trim={10pt 10pt 10pt 10pt},valign = c]{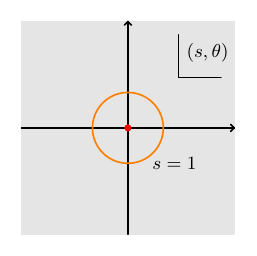}
        \end{equation*}
        \caption*{(a)}
      \end{minipage}
      \begin{minipage}[b]{0.5\columnwidth}
        \centering
        \begin{equation*}
        \adjincludegraphics[scale=1.5,trim={10pt 10pt 10pt 10pt},valign = c]{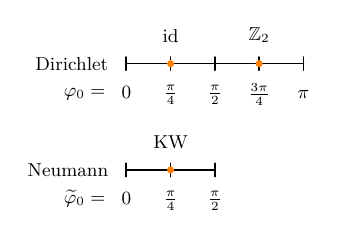}
        \end{equation*}
        \caption*{(b)}
      \end{minipage}
  
    \caption{
       Phase diagram of the Ising critical system and classification of defects in the Ising CFT.
       (a) Phase diagram of the Hamiltonian $H(s,\theta)$ in Eq.~\eqref{eq: Ising family}.
       All points except the origin, shown as the gray region, are described by the Ising CFT.
       The origin is a gapless critical point with dynamical exponent $z=2$.
       The orange loop represents the parameter space obtained by fixing $s=1$.
       Since the origin belongs to a different universality class, this loop cannot be continuously contracted, at least within this parameter plane.
       (b) Classification of codimension-1 defects in the Ising CFT.
       Conformal defects in the Ising CFT are completely classified, and their moduli space consists of the Dirichlet and Neumann families, with coordinates $\varphi_{0},\widetilde{\varphi}_{0}$ used in Ref.~\cite{Oshikawa:1996dj}.
       Among them, the three topological defects are indicated by orange dots: the identity defect, the $\mathbb{Z}_{2}$ symmetry defect, and the Kramers-Wannier duality defect.
       In particular, the only nontrivial invertible topological defect is the $\mathbb{Z}_{2}$ symmetry defect, and the $S^{1}$-family can pump this defect.
    }
    \label{fig: Ising phase diagram}
\end{figure}

Setting $\theta=0$, the Hamiltonian reduces to the well-known XY model in a transverse field.
Its phase diagram is also well known: for $s\neq0$, the system is gapless and belongs to the Ising universality class, while at $s=0$ it exhibits a gapless critical point with dynamical exponent $z=2$ \cite{Franchini_2017}.
Varying $\theta$ simply amounts to a unitary transformation, so the energy spectrum is independent of $\theta$.
Consequently, the phase diagram in the $(s,\theta)$ plane consists of an Ising critical phase for all $s\neq0$, whereas the point $s=0$ corresponds to the gapless critical system with dynamical exponent $z=2$.
A schematic phase diagram is shown in Fig.~\ref{fig: Ising phase diagram}~(a).

Hereafter, we focus on the loop obtained by fixing $s=1$:
\begin{equation}\label{eq: Ising family s1}
    H_{\rm Ising}(\theta) \coloneq -\sum_{j} Z_{j}^{\theta}Z_{j+1}^{\theta} -\sum_{j} X_{j}.
\end{equation}
We note that this can be regarded as a pivotal construction between two different symmetry enriched critical systems discussed in \cite{Verresen:2019igf,Prembabu:2025qvi}.
Since the point $s=0$ belongs to a different universality class, this loop cannot be continuously contracted to a point at least within the $(s,\theta)$ plane while preserving the universality class.
In the following, we will demonstrate this nontriviality through the pump of the topological line.

\paragraph{Textured Hamiltonian}

To establish the nontriviality of a family of systems, it is useful to consider a textured Hamiltonian.
As discussed in Sec.\ref{sec: introduction}, textured Hamiltonians are well understood for gapped systems.
Here, we extend this construction to gapless systems.

For an $S^{1}$ family of Hamiltonians $H(\theta)$ that flow to the same CFT in the IR, we consider a family of spatially inhomogeneous Hamiltonians $H^{\mathrm{text.}}(\theta)$ satisfying the following conditions:
\begin{itemize}
       \item For all sufficiently negative sites $j$, the local terms are those of $H(0)$, while for all sufficiently positive sites $j$, they are those of $H(\theta)$.
       \item Additional local terms with finite support near sites $0$ are introduced so that the defects appearing at the interfaces in the IR are topological for all $\theta$.
\end{itemize}
Here, a conformal defect is topological if its transmission coefficient is $1$, which implies that the defect can be freely deformed without affecting the correlation functions of local operators\cite{Quella:2006de}.
We call such a Hamiltonian a textured Hamiltonian.

\begin{figure}[t]
    \begin{minipage}[b]{0.5\columnwidth}
        \centering
        \begin{equation*}
        \adjincludegraphics[scale=1.25,trim={10pt 10pt 10pt 10pt},valign = c]{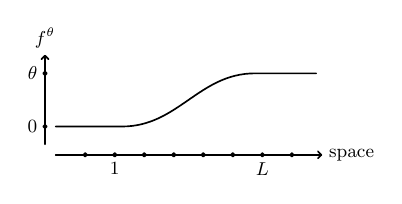}
        \end{equation*}
        \caption*{(a)}
      \end{minipage}
      \begin{minipage}[b]{0.5\columnwidth}
        \centering
        \begin{equation*}
        \adjincludegraphics[scale=1.25,trim={10pt 10pt 10pt 10pt},valign = c]{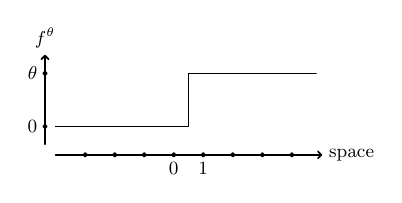}
        \end{equation*}
        \caption*{(b)}
      \end{minipage}
  
    \caption{
       Schematic illustrations of profile functions.
       (a) Generic structure of a profile function.
       Asymptotically, the function $f^{\theta}$ varies spatially from $0$ for sufficiently negative $j$ to $\theta$ for sufficiently positive $j$.
       (b) An extreme example in which a kink-like texture is introduced only between sites $0$ and $1$.
    }
    \label{fig: Ising texture}
\end{figure}

For example, suppose that the family $H(\theta)$ is generated by conjugation with onsite unitary operators $u(\theta)$:
\begin{equation}
       H(\theta)=\prod_{j} u(\theta)H(0)\prod_{j} u(\theta)^{\dagger}.
\end{equation}
In this case, a textured Hamiltonian can be constructed using a profile function $f^{\theta}:\mathbb{Z}\to \mathbb{R}$ satisfying $f^{\theta}_{j}=0$ for all sufficiently negative $j$ and $f^{\theta}_{j}=\theta$ for all sufficiently positive $j$, as
\begin{equation}
       H^{\mathrm{text.}}(\theta) = \prod_{j} u(f^{\theta}_{j})H(0)\prod_{j} u(f^{\theta}_{j})^{\dagger}.
\end{equation}
See Fig.~\ref{fig: Ising texture}~(a) for a schematic illustration of the profile function.
For rational CFTs, we expect that a textured Hamiltonian can be constructed by adding suitable local terms, since the number of relevant or marginal operators on an invertible topological defect is finite.
Although a general proof is not yet available, we provide supporting evidence in Appendix~\ref{sec: Smooth Interface in the Ising Model}, where we explicitly construct a textured Hamiltonian for a family of Ising models along a non-unitary direction, namely the radial $s$ direction.
In the following discussion, we consider families of Hamiltonians generated by conjugation with onsite unitary operators as concrete examples for which the existence of a textured Hamiltonian is guaranteed.

\paragraph{Nontriviality of the $S^1$-family}

Let us focus on the $S^{1}$ family of Ising models $H_{\rm Ising}(\theta)$ in Eq.~\eqref{eq: Ising family s1}.
Since this family is generated by conjugation with onsite unitary operators, a textured Hamiltonian can be easily constructed.
As discussed above, we can construct it using a suitable profile function $f^{\theta}:\mathbb{Z}\to[0,\theta]$.
The spectrum of the textured Hamiltonian is independent of the texture profile since two different textures are related by a local unitary transformation.
Thus, we consider an extreme case in which a kink-like texture is introduced between sites $0$ and $1$, as shown in Fig.~\ref{fig: Ising texture}~(b):
\begin{equation}
    H_{\rm Ising}^{\rm text.}(\theta) \coloneq -\sum_{j<0} Z_{j}Z_{j+1} - Z_{0}Z_{1}^{\theta} -\sum_{j>0} Z_{j}^{\theta}Z_{j+1}^{\theta} - \sum_{j} X_{j}.
\end{equation}
By definition, at $\theta=2\pi$, the textured Hamiltonian coincides with $H(s=1,\theta=0)$ everywhere except near site $0$.
Explicitly, the Hamiltonian is given by
\begin{equation}
       H_{\rm Ising}^{\rm text.}(2\pi) \coloneq -\sum_{j\neq0} Z_{j}Z_{j+1} - \sum_{j} X_{j} + Z_{0}Z_{1}.
\end{equation}
Namely, it is the transverse-field Ising model with a $\mathbb{Z}_{2}$-symmetry twist, and in the IR it corresponds to an insertion of the $\mathbb{Z}_{2}$ topological defect.
In the IR CFT, this can be interpreted as the pumping of the $\mathbb{Z}_{2}$-symmetry defect.
The defects in the Ising CFT are completely classified \cite{Oshikawa:1996dj}, and the $\mathbb{Z}_{2}$ topological line cannot be continuously deformed into the identity defect while preserving its topological nature (Fig.~\ref{fig: Ising phase diagram}~(b)).
Since 1-parameter families of microscopic theories with a common IR limit are expected to be classified by codimension-1 invertible topological defects of that IR theory, this result implies the nontriviality of the $S^1$-family.\footnote{
       At least in the case of unitary rational CFTs, it is known that there is a one-to-one correspondence between codimension-1 invertible topological defects and automorphisms of theories\cite{Davydov:2010rm}.
       An $S^{1}$-family of theories is classified by the automorphism used to glue the theory after going once around the $S^{1}$.
       This suggests a correspondence between the classification of $S^{1}$-families and that of invertible topological defects.
}
For an alternative proof of the nontriviality of this Ising $S^{1}$ family, see Appendix~\ref{sec: alternative construction}.

The above argument shows that $H_{\rm Ising}(\theta)$ cannot be continuously contracted to a point while preserving its universality class.
Formally, this means that the space of lattice Hamiltonians whose IR theory is the Ising CFT contains a nontrivial loop.
Motivated by this prototypical example, it is natural to consider the following problem: given a fixed IR CFT, study the moduli space of lattice Hamiltonians that realize this CFT in the IR and investigate the homotopy type of the moduli space.
As a concrete example, in the next section, we take the $SU(2)_{k}$ WZW model as our IR CFT and demonstrate the existence of a homotopically nontrivial $S^{4}$-family in the corresponding moduli space.

\section{Heisenberg family}
\label{sec: Heisenberg family}

\subsection{Model Construction}

\paragraph{Heisenberg model}
As another example of a gapless family, we consider the Heisenberg model with several parameters.
The Heisenberg model is defined on a Hilbert space $\mathcal{H} = \bigotimes_{j\in\mathbb{Z}} \mathbb{C}^{2}$, and the Hamiltonian is given by
\begin{equation}
       H_{\rm Heisenberg} \coloneq \sum_{j} \vec{\sigma}_{j}^{\rm T}\cdot \vec{\sigma}_{j+1} = \sum_{j} (\sigma_{j}^{1}\sigma_{j+1}^{1} + \sigma_{j}^{2}\sigma_{j+1}^{2} + \sigma_{j}^{3}\sigma_{j+1}^{3}),
\end{equation}
where $\vec{\sigma_{j}}\coloneq (\sigma_{j}^{1},\sigma_{j}^{2},\sigma_{j}^{3})^{\rm T}$ is the vector of Pauli matrices at site $j$.\footnote{
    Here, we use the symbol $\cdot$ to denote multiplication in which $\vec{\sigma}$ is regarded as a three-dimensional vector, in order to distinguish it from operator multiplication in which the Pauli matrices are regarded as $2\times 2$ operators acting on the Hilbert space. For example, $\vec{\sigma}_{j}^{\rm T}\cdot\vec{\sigma}_{j+1}$ denotes the inner product of two vectors, and $M\cdot\vec{\sigma}_{j}$, with a $3\times 3$ matrix $M\in SO(3)$, denotes the action of a rotation on a three-dimensional vector.
}
The Hamiltonian has an $SU(2)$ symmetry, which acts on the local Hilbert space $\mathbb{C}^{2}$ via the fundamental representation $u_{g}$ for $g\in SU(2)$.
This action induces an $SO(3)$ action on the local operators $\vec{\sigma}_{j}$, which is given by
\begin{equation}
       \vec{\sigma}_{j} \mapsto u_{g}\vec{\sigma}_{j}u_{g}^{\dagger}=R_{g}\cdot\vec{\sigma}_{j},
\end{equation}
where $R_{g}$ is the rotation matrix corresponding to $g$.
In what follows, we introduce a symmetry interpolation method and demonstrate how it can be used to construct an $S^{4}$-family of Heisenberg models.
A general discussion of the symmetry interpolation method is given in Sec.~\ref{sec: symmetry interpolation}.

\paragraph{Symmetry interpolation}
We now develop the symmetry interpolation method for constructing an $S^{4}$-family of Heisenberg models.
Consider the space of linear embeddings of the local Hilbert space into a larger Hilbert space $\mathbb{C}^{\infty}$:\footnote{
       Note that although the local Hilbert space is embedded into an infinite-dimensional Hilbert space, this infinite-dimensional Hilbert space is defined as an inductive limit and can be restricted to a finite-dimensional subspace in practice.
       In fact, to construct the $S^4$-family discussed below, it is sufficient to embed the local Hilbert space into a five-dimensional Hilbert space.
       For further details, see Sec.~\ref{sec: symmetry interpolation}.
}
\begin{equation}
       V_{2,\infty}(\mathbb{C}) = \lim_{N\to \infty}\{f:\mathbb{C}^{2} \hookrightarrow \mathbb{C}^{N}\left.\right| \text{linear, isometric}\}.
\end{equation}
Here, a linear embedding $f$ is said to be isometric if it preserves the inner product, i.e., $f^{\dagger}f= \mathrm{id}_{\mathbb{C}^{2}}$.
For each $f\in V_{2,\infty}(\mathbb{C})$, we can define the action of $g\in SU(2)$ as follows:
\begin{equation}
       f^{g}(v) \coloneq f(u_{g}v),\quad v\in \mathbb{C}^{2}.
\end{equation}
It is known that this action is free and that $V_{2,\infty}(\mathbb{C})$ is contractible.
Therefore, $V_{2,\infty}(\mathbb{C})$ provides a model for the total space $ESU(2)$.\footnote{
       For a compact group $G$, let $EG$ denote a contractible space on which $G$ acts freely.
       The quotient space $EG/G$ is denoted by $BG$ and is called the classifying space of $G$.
       Although the classifying space admits various realizations, it is known to be unique up to homotopy equivalence.
}

For each embedding $f$, we can define an embedding of the local operators $\vec{\sigma}_{j}$ acting on the larger Hilbert space $\mathbb{C}^{\infty}$ as follows:
\begin{equation}
       \widetilde{f}(\vec{\sigma}_{j}) \coloneq f \vec{\sigma}_{j}  f^{\dagger}.
\end{equation}
We note that these operators satisfy the same commutation relations as the original operators $\vec{\sigma}_{j}$, and hence they can be regarded as a representation of the local operators in the larger Hilbert space.
Using this embedding, we can construct a family of Hamiltonians labeled by $f\in V_{2,\infty}(\mathbb{C})$:
\begin{equation}\label{eq: Heisenberg family}
       H_{\rm Heisenberg}([f]) \coloneq \sum_{j} \widetilde{f}(\vec{\sigma}_{j})^{\rm T}\cdot \widetilde{f}(\vec{\sigma}_{j+1}) + \Delta \sum_{j}( 1 - P_{j}^{f}), \quad f\in V_{2,\infty}(\mathbb{C}),
\end{equation}
where $P_{j}^{f}\coloneq f_{j}f_{j}^{\dagger}$ is the projection operator onto the image of $f$ at site $j$, and $\Delta$ is a large positive constant.
The parameter $[f]$ denotes the equivalence class of the free $SU(2)$-action, that is,
\begin{equation}
       [f]=[f'] \stackrel{\mathrm{def}}{\iff} f'=f^{g},
\end{equation}
for some $g\in SU(2)$.
In fact, under the $SU(2)$ action, the local operators transform as
\begin{equation}
       \widetilde{f}^{g}(\vec{\sigma}_{j})\coloneq f^{g} \vec{\sigma}_{j}  (f^{g})^{\dagger} = f u_{g} \vec{\sigma}_{j} u_{g}^{\dagger}  f^{\dagger} = f (R_{g}\cdot \vec{\sigma}_{j}) f^{\dagger} = R_{g}\cdot \widetilde{f}(\vec{\sigma}_{j}).
\end{equation}
Thus, we can check that the interaction therm is independent of the choice of representative $f$ as follows:
\begin{align}
       \widetilde{f}^{g}(\vec{\sigma}_{j})^{\rm T}\cdot \widetilde{f}^{g}(\vec{\sigma}_{j+1})
       =\widetilde{f}(\vec{\sigma}_{j})^{\rm T}\cdot R_{g}^{T} R_{g} \cdot \widetilde{f}(\vec{\sigma}_{j+1})
       = \widetilde{f}(\vec{\sigma}_{j})^{\rm T}\cdot \widetilde{f}(\vec{\sigma}_{j+1}).
\end{align}
Also, it is obvious that the projection term is independent of the choice of representative $f$.
Thus, the Hamiltonian is independent of the representative $f$ and hence descends to a well-defined function on $BSU(2)\simeq ESU(2)/SU(2)$.

As discussed above, the embedded operators have support only on the image of $P_j^{f}$ and satisfy exactly the same algebraic relations there as the original operators before embedding.
Moreover, by taking $\Delta$ sufficiently large, states outside the image of $P_j^{f}$ are pushed to high energies and therefore do not contribute to the low-energy spectrum.
Consequently, for every $[f]$, $H_{\rm Heisenberg}([f])$ has exactly the same low-energy description as the Heisenberg model and is, in particular, described by the $SU(2)_1$ WZW model in the IR.

\paragraph{Nontriviality of the $BSU(2)$-family}
As discussed in the Introduction, the texture-based argument suggests that an $X$-family of critical systems can carry a nontrivial class in $\mathrm{H}^{4}(X,\mathbb{Z})$.
For the case of the family parameterized by $BSU(2)$, it is expected that the non-triviality takes values in
\begin{equation}
       \mathrm{H}^{4}(BSU(2);\mathbb{Z}) \cong \mathbb{Z}.
\end{equation}
Here, since it is difficult to show this nontriviality directly, we instead aim to understand it through defect pumping, as in the case of the Ising family.

Since $BSU(2)$ is an infinite-dimensional space, it is difficult to deal directly with a $BSU(2)$-parameterized Hamiltonian.
We therefore consider a finite-dimensional approximation of $BSU(2)$ by $\Sigma SU(2)\sim S^4$.\footnote{
       For a pointed space $(X,x_0)$, we define its suspension by
       \begin{equation}
       \Sigma X\coloneq (X\times[0,1])/\{(x,0)\sim (x_{0},0), (x,1)\sim (x_{0},1), (x_{0},t)\sim (x_{0},0)\}
       \end{equation}
       In particular, for $X=S^N$, its suspension is homeomorphic to $S^{N+1}$, that is, $\Sigma S^N\simeq S^{N+1}$.
}
More precisely, we construct an appropriate map 
\begin{equation}\label{eq: appropriate map}
       c:\Sigma SU(2) \to BSU(2)
\end{equation}
and pull back the family along this map.
The choice of a map $\Sigma SU(2) \to BSU(2)$ is homotopically equivalent to the choice of a map $SU(2)\to SU(2)$ through the isomorphism
\begin{equation}
       [\Sigma SU(2), BSU(2)]\cong [SU(2),SU(2)].
\end{equation}
We therefore choose $c:\Sigma SU(2) \to BSU(2)$ to be the map corresponding to $id_{SU(2)}:SU(2)\to SU(2)$.
As a result, we obtain a family of Heisenberg models parameterized by $\Sigma SU(2) \simeq S^{4}$.
For details of the explicit construction of this family, see Sec.~\ref{sec: symmetry interpolation}.
The map $c$ induces a transgression map:
\begin{equation}
       \tau: \mathrm{H}^{4}(BSU(2);\mathbb{Z}) \to \mathrm{H}^{4}(\Sigma SU(2);\mathbb{Z}).
\end{equation}
It is known that this transgression is an isomorphism, and hence the nontriviality of the $BSU(2)$-family is measured by the nontriviality of the $\Sigma SU(2)$-family.
We write the coordinates of $\Sigma SU(2)$ as $\{(g,t)\left.\right| t\in [0,1],g\in SU(2)\}$, and define the $\Sigma SU(2)$-family of the Heisenberg model by restricting the $BSU(2)$-family to $\Sigma SU(2)$:
\begin{equation}\label{eq: Heisenberg family restricted}
       H_{\rm Heisenberg}(g,t) \coloneq H_{\rm Heisenberg}([f]), \;\; [f] \in \Sigma SU(2).
\end{equation}

Now, by the general construction described in Sec.~\ref{sec: symmetry interpolation}, for each $g\in SU(2)$ one can construct a textured Hamiltonian with respect to the parameter $t\in [0,1]$.
This gives an $SU(2)$-parameterized family of topological invertible defects of the Heisenberg model, whose Hamiltonian is the Heisenberg model with a $g$-symmetry twist:
\begin{equation}\label{eq: Heisenberg textured Hamiltonian}
       H_{\rm Heisenberg}^{\rm text.}(g) \coloneq \sum_{j\neq0} \vec{\sigma}_{j}^{\rm T}\cdot \vec{\sigma}_{j+1} + \vec{\sigma}_{0}^{\rm T}\cdot R_{g}\cdot \vec{\sigma}_{1} + \Delta \sum_{j}( 1 - P_{j}).
\end{equation}

Taking the IR CFT limit of Eq.~\eqref{eq: Heisenberg textured Hamiltonian}, we expect it to flow to the $SU(2)_{1}$ WZW model with an invertible topological defect.
The $SU(2)_{1}$ WZW model has the global symmetry
\begin{equation}
       G_{SU(2)_{1}} =\frac{SU(2)_{L}\times SU(2)_{R}}{\mathbb{Z}_{2}}\cong SO(4),
\end{equation}
and hence there is an associated family of invertible topological defects $\{D_{h}\left.\right| h\in SO(4)\}$ \cite{Fuchs:2007tx,Cheng:2020rpl}.
As we will see, the IR CFT corresponding to $H_{\rm Heisenberg}^{\rm text.}(g)$ is the $SU(2)_{1}$ WZW model with one of these symmetry defects.
This can be interpreted as the pumping of a symmetry defect.
As $g$ varies over $SU(2)$, we obtain an $SU(2)$-family of invertible defects in the WZW model.
In the next section, we compute the higher Berry phase of this defect family.
This amounts to detecting the topological nontriviality of the $\Sigma SU(2)$-family via the suspension isomorphism
\begin{equation}
       \mathrm{H}^{4}(\Sigma SU(2);\mathbb{Z}) \cong \mathrm{H}^{3}(SU(2);\mathbb{Z}).
\end{equation}

\subsection{Higher Berry phase for the defect family}

Using the construction described above, we obtain a continuous family of defects.
In this section, we compute the higher Berry phase of this defect family and show that it is nontrivial.
For the definition of the higher Berry phase for conformal defects, see Appendix~\ref{sec: defect higher berry phase}.

The IR limit of the Hamiltonian $H_{\rm Heisenberg}^{\rm text.}(g)$ is described by the $SU(2)_1$ WZW model with the invertible topological operator
\begin{equation}
       W_{g} \coloneq \exp\left(i\omega^{a} \int_{\gamma} \frac{dz}{2\pi i} J^{a}(z)\right) \exp\left(-i\omega^{a} \int_{\gamma} \frac{d\bar{z}}{2\pi i} \bar{J}^{a}(\bar{z})\right),
\end{equation}
inserted along the time direction.
Here, $\omega^a$ are real parameters specifying the group element $g=\exp(i\omega^a T^a)\in SU(2)$, where $T^a$ are the generators of $\mathfrak{su}(2)$.
The operators $J^{a}$ and $\bar{J}^{a}$ are the holomorphic and anti-holomorphic currents, respectively, that satisfy the $SU(2)$ current operator product expansion (OPE) at level $1$:
\begin{equation}
       J^{a}(z)J^{b}(w)\sim \frac{\frac{1}{2}\delta^{ab}}{(z-w)^{2}} + \frac{i\epsilon^{abc}J^{c}(w)}{z-w},\quad
       \bar{J}^{a}(\bar{z})\bar{J}^{b}(\bar{w})\sim \frac{\frac{1}{2}\delta^{ab}}{(\bar{z}-\bar{w})^{2}} + \frac{i\epsilon^{abc}\bar{J}^{c}(\bar{w})}{\bar{z}-\bar{w}}.       
\end{equation}

\begin{figure}[t]
        \centering
        \begin{equation*}
        \adjincludegraphics[scale=1.1,trim={10pt 10pt 10pt 10pt},valign = c]{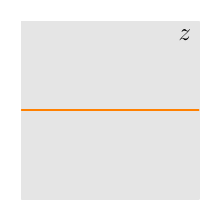}
        \quad\quad\longrightarrow\quad\quad
        \adjincludegraphics[scale=1.1,trim={10pt 10pt 10pt 10pt},valign = c]{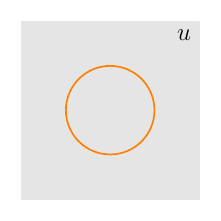}
        \quad\quad\longrightarrow\quad\quad
        \adjincludegraphics[scale=1.1,trim={10pt 10pt -20pt 10pt},valign = c]{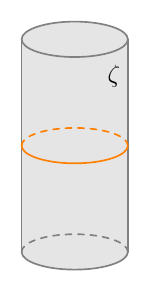}
        \end{equation*}
  
    \caption{
       Schematic illustration of a conformal map that takes the defect opertor inserted on the plane to a cycle on the cylinder.
       Since the chiral current has conformal weight one, the conformal factor arising from each transformation is canceled by the integration measure.
    }
    \label{fig: defect config}
\end{figure}

Let us show that the IR limit of the $g$-symmetry twist corresponds to $W_{g}$.
Since the operator $W_{g}$ is topological, the contour can be continuously deformed without affecting the correlation functions.
We therefore choose $\gamma$ to lie along the spatial direction, and in particular take it to be the real axis.
See Fig.~\ref{fig: defect config} for a schematic illustration of the invertible topological operator.

Next, consider the Cayley transformation
\begin{equation}
       z=i\frac{1+u}{1-u}.
\end{equation}
Under this conformal map, the invertible topological defect is mapped to the unit circle.
Since the current operators have conformal weight $1$, they transform as
\begin{equation}
       J^{a}_{\rm disc}(u) = \left(\frac{dz}{du}\right)J^{a}(z), \quad \bar{J}^{a}_{\rm disc}(u) = \left(\frac{d\bar{z}}{d\bar{u}}\right)\bar{J}^{a}(\bar{z}),
\end{equation}
so that the contour integrals remain invariant:
\begin{equation}
       \int_{\mathrm{Im} z=0} \frac{dz}{2\pi i} J^{a}(z)
       = \int_{\abs{u}=1} \frac{du}{2\pi i} J^{a}_{\rm disc}(u),
       \quad
       \int_{\mathrm{Im} \bar{z}=0} \frac{d\bar{z}}{2\pi i} \bar{J}^{a}(\bar{z})
       = \int_{\abs{\bar{u}}=1} \frac{d\bar{u}}{2\pi i} \bar{J}^{a}_{\rm disc}(\bar{u}).
\end{equation}

We now map the theory from the complex plane to the cylinder.
Introducing the cylinder coordinates
\begin{equation}
    \zeta=\tau+i\sigma,
\end{equation}
the conformal map is
\begin{equation}
    u=e^{\zeta}.
\end{equation}
The current operators then transform as follows:
\begin{equation}
       J^{a}_{\rm cyl.}(\zeta) = \left(\frac{du}{d\zeta}\right)J^{a}_{\rm disc}(u),
       \qquad
       \bar{J}^{a}_{\rm cyl.}(\zeta) = \left(\frac{d\bar{u}}{d\bar{\zeta}}\right)\bar{J}^{a}_{\rm disc}(\bar{u}).
\end{equation}
Hence the contour integrals are again invariant:
\begin{equation}
       \int_{\abs{u}=1} \frac{du}{2\pi i} J^{a}_{disc}(u)
       =
       \int_{\mathrm{Re}\,\zeta=0} \frac{d\zeta}{2\pi i} J^{a}_{\rm cyl.}(\zeta),
       \quad
       \int_{\abs{\bar{u}}=1} \frac{d\bar{u}}{2\pi i} \bar{J}^{a}_{disc}(\bar{u})
       =
       \int_{\mathrm{Re}\,\bar{\zeta}=0} \frac{d\bar{\zeta}}{2\pi i} \bar{J}^{a}_{\rm cyl.}(\bar{\zeta}).
\end{equation}
The unit circle specified by $\abs{u}=1$ is mapped to the line $\mathrm{Re}\,\zeta=0$ on the cylinder.
Therefore, expressing the contour integrals in terms of $\sigma$, we obtain
\begin{equation}
       \int_{\mathrm{Re}\,\zeta=0} \frac{d\zeta}{2\pi i} J^{a}_{\rm cyl.}(\zeta) = \int_{0}^{2\pi} \frac{d\sigma}{2\pi} J^{a}_{\rm cyl.}(\sigma),
       \quad
       \int_{\mathrm{Re}\,\bar{\zeta}=0} \frac{d\bar{\zeta}}{2\pi i} \bar{J}^{a}_{\rm cyl.}(\bar{\zeta}) = - \int_{0}^{2\pi} \frac{d\sigma}{2\pi} \bar{J}^{a}_{\rm cyl.}(\sigma),
\end{equation}
where $J^{a}_{\rm cyl.}(\sigma)$ and $\bar{J}^{a}_{\rm cyl.}(\sigma)$ are shorthand for $J^{a}_{\rm cyl.}(\tau=0,\sigma)$ and $\bar{J}^{a}_{\rm cyl.}(\tau=0,\sigma)$, respectively.
Consequently, the defect operator on the cylinder takes the form
\begin{equation}
       W_{g} = \exp\left( i\omega^{a} \int_{0}^{2\pi} \frac{d\sigma}{2\pi} \left[ J^{a}_{\rm cyl.}(\sigma) + \bar{J}^{a}_{\rm cyl.}(\sigma) \right] \right) = \exp(i\omega^{a}(J_{0}^{a}+\bar{J}_{0}^{a})).
\end{equation}
Here, $J_{n}^{a}$ and $\bar{J}_{n}^{a}$ denote the modes of the holomorphic and antiholomorphic currents, respectively, defined by
       \begin{equation}
              J_{n}^{a} \coloneq \oint \frac{dz}{2\pi i} z^{n} J^{a}(z), \;\;
              \bar{J}_{n}^{a} \coloneq -\oint \frac{d\bar{z}}{2\pi i} \bar{z}^{n} \bar{J}^{a}(\bar{z}),
       \end{equation}
and $J_{0}^{a}$ and $\bar{J}_{0}^{a}$ are the corresponding zero modes.\footnote{
       Note that, when we parametrize the contour by $z=e^{i\sigma}$ and $\bar{z}=e^{-i\sigma}$, the minus sign in the definition of $\bar{J}_{n}^{a}$ is canceled by the additional minus sign arising from $d\bar{z}=-i\bar{z}d\sigma$.
}
This is nothing but the well-known topological operator in the WZW model corresponding to the $g$-symmetry defect of the Heisenberg model.
We have thus confirmed that $W_{g}$ corresponds to the IR limit of the symmetry defect in $H^{\rm text.}_{\rm Heisenberg}(g)$.

\begin{figure}[t]
        \centering
        \begin{equation*}
        \adjincludegraphics[scale=1.1,trim={10pt 10pt 10pt 10pt},valign = c]{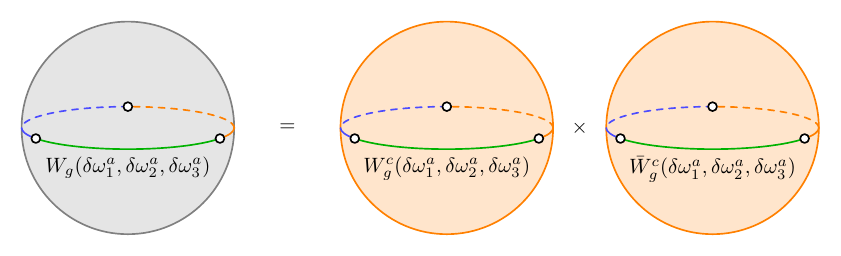}
        \end{equation*}
  
    \caption{
       To compute the higher Berry phase of the defect family, we divide the equator of the sphere into three intervals and insert slightly different defects along them.
       Here, the different colors represent different defects.
       In the present case, the topological defects can be decomposed into independently acting holomorphic and anti-holomorphic parts.
       The sphere partition function of the full CFT therefore factorizes into holomorphic and anti-holomorphic contributions, reducing the calculation to that of a chiral CFT sphere partition function with a chiral defect operator inserted.
       Here, gray sphere represents the partition function of the full CFT, while orange spheres represent that of the chiral CFT.
    }
    \label{fig: defect higher Berry phase}
\end{figure}

Now let us compute the higher Berry connection and curvature for this defect family.
For the definitions of the higher Berry connection and curvature for conformal defects, see Appendix~\ref{sec: defect higher berry phase}.
Since the defects considered here are realized as an integral of the current operators along a line, the higher Berry connection and curvature can be computed by inserting a modulated defect operator into the sphere partition function.
The calculation therefore reduces to evaluating the following partition function:
\begin{align}\label{eq: defect higher Berry phase}
       \bra{0} W_{g}(\delta\omega^{a}_{1},\delta\omega^{a}_{2},\delta\omega^{a}_{3}) \ket{0},
\end{align}
where $\ket{0}$ is the vacuum states of the full CFT and a modulated defect operator $W_{g}(\delta\omega^{a}_{1},\delta\omega^{a}_{2},\delta\omega^{a}_{3})$ is defined by
\begin{equation}
       W_{g}(\delta\omega^{a}_{1},\delta\omega^{a}_{2},\delta\omega^{a}_{3}) \coloneq \exp\left(i \int_{0}^{2\pi} \frac{d\sigma}{2\pi} (\omega^{a} + \omega^{a}(\sigma)) \left[J^{a}_{\rm cyl.}(\sigma) + \bar{J}^{a}_{\rm cyl.}(\sigma)\right] \right),
\end{equation}
with the modulated parameter $\omega^{a}(\sigma)$ defined by
\begin{equation}
       \omega^{a}(\sigma)=
       \begin{cases}
              \delta\omega^{a}_{1}, & \sigma\in[0,\theta_{1}),\\
              \delta\omega^{a}_{2}, & \sigma\in[\theta_{1},\theta_{2}),\\
              \delta\omega^{a}_{3}, & \sigma\in[\theta_{2},2\pi).
       \end{cases}
\end{equation}
Since the defect operator can be decomposed into holomorphic and anti-holomorphic parts, the expression above factorizes as follows:
\begin{equation}
       \bra{0} W_{g}(\delta\omega^{a}_{1},\delta\omega^{a}_{2},\delta\omega^{a}_{3}) \ket{0}
       = \bra{0}_{c} W_{g}^{c}(\delta\omega^{a}_{1},\delta\omega^{a}_{2},\delta\omega^{a}_{3}) \ket{0}_{c}\times \bra{\bar{0}}_{c} \overline{W}_{g}^{c}(\delta\omega^{a}_{1},\delta\omega^{a}_{2},\delta\omega^{a}_{3}) \ket{\bar{0}}_{c},
\end{equation}
where $\ket{0}_{c}$ and $\ket{\bar{0}}_{c}$ are the vacuum states of the holomorphic and anti-holomorphic sectors, respectively, and $W_{g}^{c}$ and $\overline{W}_{g}^{c}$ are the holomorphic and anti-holomorphic contributions of the defect, respectively:
\begin{align}
       \begin{aligned}
              W_{g}^{c}(\delta\omega^{a}_{1},\delta\omega^{a}_{2},\delta\omega^{a}_{3}) &\coloneq \exp\left(i \int_{0}^{2\pi} \frac{d\sigma}{2\pi} (\omega^{a} + \omega^{a}(\sigma)) J^{a}_{\rm cyl.}(\sigma) \right),\\
              \overline{W}_{g}^{c}(\delta\omega^{a}_{1},\delta\omega^{a}_{2},\delta\omega^{a}_{3}) &\coloneq \exp\left(i \int_{0}^{2\pi} \frac{d\sigma}{2\pi} (\omega^{a} + \omega^{a}(\sigma)) \bar{J}^{a}_{\rm cyl.}(\sigma) \right).       
       \end{aligned}
\end{align}
A schematic illustration of this decomposition is shown in Fig.~\ref{fig: defect higher Berry phase}.
The contribution from the holomorphic current is precisely the computation carried out in \cite{Choi:2025ebk}, and the result is
\begin{align}
       \begin{aligned}
              &\bra{0}_{c} W^{c}_{g}(\delta\omega^{a}_{1},\delta\omega^{a}_{2},\delta\omega^{a}_{3}) \ket{0}_{c}\\
              &= 1 + \frac{i}{8\pi}\left(\delta\omega_{(1)}^{\left[a,\right.}\delta\omega_{(2)}^{\left.b\right]} + \delta\omega_{(2)}^{\left[a,\right.}\delta\omega_{(3)}^{\left.b\right]} + \delta\omega_{(3)}^{\left[a,\right.}\delta\omega_{(1)}^{\left.b\right]}\right) (X^{-2}(e^{X}-1_{3} -X))^{ba} + \mathcal{O}(\delta\omega^{3}),
       \end{aligned}
\end{align}
where $\delta\omega_{(1)}^{\left[a,\right.}\delta\omega_{(2)}^{\left.b\right]} \coloneq \delta\omega_{(1)}^{a}\delta\omega_{(2)}^{b} - \delta\omega_{(1)}^{b}\delta\omega_{(2)}^{a}$ and $X^{bc} = -\sqrt{2}\omega^{a}\epsilon^{abc}$.
Therefore, the contribution from the holomorphic part of the higher Berry connection is given by 
\begin{equation}
       \mathcal{B}^{\rm hol.} = \frac{i}{4\pi} (X^{-2}(e^{X}-1_{3} -X))^{ba} d\omega^{a}\wedge d\omega^{b},
\end{equation}
and the higher Berry curvature $\mathcal{H}^{\rm hol.} \coloneq d\mathcal{B}^{\rm hol.}$ coincides with the Wess-Zumino term:
\begin{equation}
       \mathcal{H}^{\rm hol.} = \mathcal{H}_{\rm WZ}^{(k=1)}.
\end{equation}
Here $\mathcal{H}_{\rm WZ}^{(k)}$ denotes the level-$k$ Wess-Zumino term,
\begin{equation}
       \mathcal{H}_{\rm WZ}^{(k)} \coloneq \frac{k}{12\pi} \mathrm{tr}(g^{-1}dg\wedge g^{-1}dg \wedge g^{-1}dg).
\end{equation}
In particular, the integral of the holomorphic part of the higher Berry curvature over the $SU(2)$ is
\begin{equation}\label{eq: holomorphic contribution}
       \frac{1}{2\pi}\int_{SU(2)} \mathcal{H}^{\rm hol.} = 1.
\end{equation}

It remains to evaluate the anti-holomorphic contribution in Eq.~\eqref{eq: defect higher Berry phase}.
Using the folding trick, we obtain
\begin{align}
       \begin{aligned}
              \bra{\bar{0}}_{c} \exp\left( i \int_{0}^{2\pi} \frac{d\sigma}{2\pi} \omega^{a}(\sigma)\bar{J}^{a}_{\rm cyl.}(\sigma) \right) \ket{\bar{0}}_{c}
              = \bra{0} \exp\left( i \int_{0}^{2\pi} \frac{d\sigma}{2\pi} \omega^{a}(\sigma)\bar{J}^{a}_{\rm cyl.}(\sigma) \right) \ket{B_{0}},
       \end{aligned}
\end{align}
where $\ket{B_{0}}$ is the Cardy state corresponding to the identity operator.
In particular, it satisfies
\begin{equation}
       J^{a}_{n,\mathrm{cyl.}}\ket{B_{0}} = -\bar{J}^{a}_{-n,\mathrm{cyl.}}\ket{B_{0}}.
\end{equation}
It follows that
\begin{align}
       \begin{aligned}
              \bra{0} \exp\left( i \int_{0}^{2\pi} \frac{d\sigma}{2\pi} \omega^{a}(\sigma)\bar{J}^{a}_{\rm cyl.}(\sigma) \right) \ket{B_{0}}
              &= \bra{0} \exp\left( -i \int_{0}^{2\pi} \frac{d\sigma}{2\pi} \omega^{a}(\sigma)J^{a}_{\rm cyl.}(\sigma) \right) \ket{B_{0}}\\
              &=\bra{0}_{c} \exp\left( -i \int_{0}^{2\pi} \frac{d\sigma}{2\pi} \omega^{a}(\sigma)J^{a}_{\rm cyl.}(\sigma) \right) \ket{0}_{c}.
       \end{aligned}
\end{align}
Hence the anti-holomorphic sector reduces to exactly the same computation as the holomorphic one.
Thus, the anti-holomorphic contribution to the higher Berry curvature is also given by the Wess-Zumino term:
\begin{equation}
       \mathcal{H}^{\rm anti\text{-}hol.} = -\mathcal{H}_{\rm WZ}^{(k=1)}.
\end{equation}

The invertible topological defects of the $SU(2)_{1}$ WZW model are exhausted by
\begin{equation}
       SO(4) \cong \frac{SU(2)_{L}\times SU(2)_{R}}{\mathbb{Z}_{2}}.
\end{equation}
Thus, any family of invertible topological defects $D(x)$ can be decomposed as 
\begin{equation}
       D(x)=U_{L}(g_{L}(x))U_{R}(g_{R}(x))
\end{equation}
for some $g_{L},g_{R}\in SU(2)$.
Here, $U_{L}(g_{L}(x))= \exp(i\omega^{a}_{L}(x)J^{a}_{0})$ and $U_{R}(g_{R}(x))=\exp(i\omega^{a}_{R}(x)\bar{J}^{a}_{0})$. 
We can therefore compute the higher Berry curvature separately for $U_{L}(g_{L}(x))$ and $U_{R}(g_{R}(x))$.\footnote{
       A subtle point is that this decomposition is not unique, and we can choose the other decomposition $D(x)=U_{L}(-g_{L}(x))U_{R}(-g_{R}(x))$.
       However, since the higher Berry curvatures are given by the WZ term, they are invariant under $g_{L}\mapsto -g_{L}$ and $g_{R}\mapsto -g_{R}$, and hence do not depend on this choice.
}
The integrals of the individual higher Berry curvatures are invariant under continuous deformations of $D(x)$ and thus provide topological invariants of the family of topological defects.

This allows us to define the higher Berry curvature separately for the holomorphic and anti-holomorphic sectors, namely the chiral higher Berry curvatures $\mathcal{H}^{\rm hol.}$ and $\mathcal{H}^{\rm anti\text{-}hol.}$.
As we saw in Eq.~\eqref{eq: holomorphic contribution}, the chiral higher Berry curvature of the topological defect is nontrivial.
We have thus confirmed that the pumped defect family carries a nontrivial topological invariant.
This invariant remains unchanged under continuous deformations within the space of invertible topological defect families.
Therefore, this establishes the nontriviality of the $BSU(2)$-family and $\Sigma SU(2)$-family of the Heisenberg models in Eq.~\eqref{eq: Heisenberg family} and Eq.~\eqref{eq: Heisenberg family restricted}.\footnote{
       We note that the total higher Berry curvature vanishes:
              \begin{equation}
                     \mathcal{H}^{\rm tot.} \coloneq \mathcal{H}^{\rm hol.} + \mathcal{H}^{\rm anti\text{-}hol.} = 0.
              \end{equation}
       The total higher Berry curvature encodes the anomaly of the topological defect.
       However, the defect family is associated with a symmetry that is realized as an onsite symmetry in the lattice model and is therefore non-anomalous.
       This explains why the total higher Berry curvature vanishes.
}

\subsection{Other examples}

The spin-$S$ Takhtajan-Babujian chain is Bethe-ansatz integrable\cite{Takhtajan:1982,Babujian:1982}, and its continuum limit is known to be described by the $SU(2)_{2S}$ WZW model\cite{Alcaraz:1988TB}.
For this model, one can follow the same line of argument as for the Heisenberg chain.
The Takhtajan-Babujian chain with spin $S$ is defined in terms of the spin-$S$ operators $\vec{S}_{j}$ as
\begin{equation}
       H_{S} \coloneq \sum_{j} Q_{2S} (\vec{S}_{j}\cdot \vec{S}_{j+1}).
\end{equation}
Here $Q_{n}$ is a polynomial of degree $n$ defined by
\begin{equation}
       Q_{n}(x) = -J \sum_{\ell=0}^{n-1} \sum_{k=\ell+1}^{n} \frac{1}{k} \prod_{m=0,m\neq \ell}^{n} \frac{x-x_{m}}{x_{\ell} - x_{m}},
\end{equation}
where $x_{\ell}=\frac{1}{2}[\ell(\ell+1) - n(\frac{n}{2}+1)]$ and $J>0$.
For low spins $S=\frac{1}{2}$ and $1$, the Hamiltonian can be expressed in a simpler form up to additive constants:
\begin{equation}
       H_{S=\frac{1}{2}} = \sum_{j} \vec{S}_{j}\cdot \vec{S}_{j+1},\quad H_{S=1} = \sum_{j} \vec{S}_{j}\cdot \vec{S}_{j+1} - (\vec{S}_{j}\cdot \vec{S}_{j+1})^{2}.
\end{equation}
The symmetry of the model is generated by
\begin{equation}
       U_{g} = \bigotimes_{j} u^{(S)}_{g},
\end{equation}
where $u^{(S)}$ denotes the spin-$S$ representation of $SU(2)$.
By performing the symmetry interpolation associated with this $SU(2)$ symmetry, one can construct a $BSU(2)$-family of Takhtajan-Babujian chains.
Using the map
\begin{equation}
       c: \Sigma SU(2) \to BSU(2)
\end{equation}
introduced in Eq.~\eqref{eq: appropriate map}, one can then construct a $\Sigma SU(2)$-family of Takhtajan-Babujian chains $H_{S}(g,t)$.
Furthermore, by constructing a textured Hamiltonian for $H_{S}^{\rm text.}(g)$ along the $t$ direction, one obtains the Takhtajan-Babujian chain with $g$-symmetry twist:
\begin{equation}
       H_{S}^{\mathrm{text.}}(g) = \sum_{j\neq 0} Q_{2S}(\vec{S}_{j}\cdot \vec{S}_{j+1}) + Q_{2S}(\vec{S}_{0}\cdot R_{g}\cdot \vec{S}_{1}) + \Delta \sum_{j}( 1 - P_{j}).
\end{equation}
Here $R_{g}$ denotes the fundamental representation of $SO(3)$.
Therefore, in the IR limit, one obtains the $SU(2)_{2S}$ WZW theory with a $g$-symmetry defect.

The computation of the corresponding higher Berry connection proceeds in exactly the same way at the formal level and reduces to the computation of
\begin{equation}
       W_{g}(\delta\omega^{a}_{1},\delta\omega^{a}_{2},\delta\omega^{a}_{3}) = \exp\left(i \int_{0}^{2\pi} \frac{d\sigma}{2\pi} (\omega^{a} + \omega^{a}(\sigma)) \left[J^{a}_{\rm cyl.}(\sigma) + \bar{J}^{a}_{\rm cyl.}(\sigma)\right] \right),
\end{equation}
where $J^{a}_{\rm cyl.}$  and $\bar{J}^{a}_{\rm cyl.}$ are the holomorphic and anti-holomorphic currents with level $2S$ on the cylinder, respectively.
As in the $S=\frac{1}{2}$ case, $W_{g}(\delta\omega^{a}_{1},\delta\omega^{a}_{2},\delta\omega^{a}_{3})$ decomposes into holomorphic and anti-holomorphic parts, whose higher Berry curvatures are given by $\pm \mathcal{H}^{(2S)}_{\mathrm{WZ}}$, respectively.
Again, the holomorphic part has the opposite sign to the anti-holomorphic part, so the total higher Berry curvature vanishes.
However, even at general levels, the invertible topological defects of the $SU(2)_{k}$ WZW model are exhausted by the $SO(4)$ symmetry defects \cite{Cheng:2020rpl}.\footnote{
       The absence of invertible topological defects beyond the $SO(4)$ symmetry defects can be understood as follows:
       Let $D$ be an invertible topological defect of the $SU(2)_{k}$ WZW model.
       Since $D$ commutes with the Virasoro operators, it preserves conformal weights.
       The only operators with conformal weights $(1,0)$ in the $SU(2)_{k}$ WZW model are the holomorphic currents $J^{a}$, and similarly, the only operators with weights $(0,1)$ are the anti-holomorphic currents $\bar{J}^{a}$.
       Therefore, there exist $R,\bar{R} \in SO(3)$ such that
       \begin{equation}
              D J^{a} D^{\dagger} = R^{ab} J^{b},\;\; D\bar{J}^{a} D^{\dagger} = \bar{R}^{ab} \bar{J}^{b}.
       \end{equation}
       These rotations of the currents are internal symmetries and can be implemented by $U_{L}(g_{L})U_{R}(g_{R})$ for some $g_{L},g_{R}\in SU(2)$.
       Then, the fusion of defects
       \begin{equation}
              U(g_{\ell})^{-1}U(g_{r})^{-1}D
       \end{equation}
       commutes with the current algebra.
       The only such invertible defects are the Verlinde lines $D_{0},D_{k/2}$.
       Thus, $D$ can be expressed as a product of a Verlinde line and an $SO(4)$ symmetry defect.
       Since such an operator is contained in the $SO(4)$ symmetry defects, we conclude that all invertible topological defects of the $SU(2)_{k}$ WZW model are $SO(4)$ symmetry defects.
       We note that this argument no longer holds if the invertibility assumption is dropped.
       Indeed, as discussed in \cite{Delmastro:2025ksn}, the $SU(2)_k$ WZW model admits continuous non-invertible topological defects for suitable choices of the level.
}
This allows us to define the chiral higher Berry curvature as a topological invariant of the family of topological defects in the $SU(2)_{k}$ WZW model.
By computing the higher Berry phase in the same way as for the Heisenberg model, we find that $\mathcal{H}^{\rm hol.}=\mathcal{H}^{(2S)}$ and $\mathcal{H}^{\rm anti\text{-}hol.}=-\mathcal{H}^{(2S)}$.
Thus, the family of topological defects has nontrivial chiral higher Berry curvature, which implies that the $\Sigma SU(2)$-family of the Takhtajan-Babujian chain is topologically nontrivial for any spin $S$.

\section{Symmetry interpolation and transgression}
\label{sec: symmetry interpolation}

In Sec.\ref{sec: Heisenberg family}, we performed symmetry interpolation for specific spin models with $SU(2)$ symmetry.
In this section, we describe symmetry interpolation for general onsite $G$ symmetry and present an explicit construction of the interpolation.

\subsection{construction}

\paragraph{Symmetry interpolation}
Let $G$ be a compact connected Lie group.
The symmetry interpolation method constructs a $BG$-parameterized families of Hamiltonians starting from a Hamiltonian with symmetry $G$.\footnote{
       The basic idea of this construction was essentially proposed in Appendix F of Kitaev's paper \cite{Kitaev:2005hzj}.
       We thank Dominic Else for pointing this out.
}
Let $\mathbb{C}^{d}$ be the local Hilbert space and a group $G$ acts on it as an onsite unitary symmetry through a faithful representation $u: G \to U(d)$.\footnote{
       The symmetry interpolation method is also applicable to non-onsite symmetries.
       For example, it was applied to non-onsite invertible symmetries in \cite{Ohyama:2026nvo}, and to non-onsite non-invertible symmetries in \cite{Inamura:2026hjl}.
}
Let us consider the space of linear embeddings of the local Hilbert space into a larger Hilbert space $\mathbb{C}^{N}$:
\begin{equation}
       V_{d,N}(\mathbb{C}) \coloneq \{f:\mathbb{C}^{d}\hookrightarrow \mathbb{C}^{N}\left.\right| \text{linear, isometric}\}.
\end{equation}
Here, a linear embedding $f$ is said to be isometric if it preserves the inner product, i.e., $f^{\dagger}f= \mathrm{id}_{\mathbb{C}^{d}}$.
The space $V_{d,N}(\mathbb{C})$ is known to be contractible when we take the inductive limit $N\to\infty$.
Moreover, $G$ acts freely on this space through changes of basis of the vector space $\mathbb{C}^d$ induced by $u$:\footnote{
       It is well known that the infinite-dimensional Stiefel manifold $V_{d,\infty}(\mathbb{C})$ provides a model for $EU(d)$; in particular, it is contractible and admits free actions of $U(n)$.
       Therefore, when a group $G$ acts on such a space through a faithful representation $u$, the contractibility of the resulting model is inherited from that of the Stiefel manifold, and the freeness of the induced $G$-action is guaranteed by the faithfulness of $u$.
}
\begin{equation}
       f^{g}(v) \coloneq f(u_{g}v), \quad g\in G, v\in \mathbb{C}^{d}.
\end{equation}
Thus, the space of embeddings
\begin{equation}
       V_{d,\infty}(\mathbb{C}) \coloneq \lim_{N\to\infty} V_{d,N}(\mathbb{C})
\end{equation}
provides a model for $EG$, and the quotient space $V_{d,\infty}(\mathbb{C})/G$ provides a model for $BG$.
The space $V_{d,\infty}(\mathbb{C})/G$ is known as the Stiefel manifold.

For each local operator $\sigma\in \mathrm{Mat}_{d}(\mathbb{C})$, we define a family of local operators parameterized by $EG$ as follows:
\begin{equation}
       \widetilde{f}(\sigma) \coloneq f \sigma  f^{\dagger}, \quad f\in V_{d,\infty}(\mathbb{C}).
\end{equation}
We note that, after choosing an appropriate basis, this amounts to considering the embedding
\begin{equation}
       \sigma \mapsto \widetilde{f}(\sigma) = \mathrm{diag}(\sigma,0,0,\ldots).
\end{equation}
The embedded operator $\widetilde{f}(\sigma)$ satisfies the same algebraic relations as the original operator $\sigma$.
Thus, we obtain an $EG$-parameterized family of Hamiltonians by replacing the local operators in the original Hamiltonian with the corresponding families of local operators on the extended Hilbert space.
To make this explicit, consider the case where the local term of the Hamiltonian is a $G$-symmetric two-body operator $\sigma_{j}\sigma_{j+1}$:
\begin{equation}
       H = \sum_{j} \sigma_{j}\sigma_{j+1}.
\end{equation}
The $EG$-parameterized family of Hamiltonians is then given by
\begin{equation}
       H(f) = \sum_{j} \widetilde{f}(\sigma_{j})\widetilde{f}(\sigma_{j+1}) +\Delta \sum_{j}(1-P_{j}^{f}), \quad f\in V_{d,\infty}(\mathbb{C}),
\end{equation}
where $P_{j}^{f}\coloneq f_{j}f_{j}^{\dagger}$ is the projection operator onto the image of the embedding $f$ at site $j$, and $\Delta$ is a large positive constant.
A priori, $H(f)$ is parameterized by $f\in EG$.
However, since the original Hamiltonian $H$ is $G$-symmetric, we have
\begin{equation}
       H(f^{g}) = H(f), 
\end{equation}
for any $g\in G$.
Indeed, the local operators transform as
\begin{align}
       \begin{aligned}
              \widetilde{f^{g}}(\sigma_{j})\widetilde{f^{g}}(\sigma_{j+1}) &= f_{j}\otimes f_{j+1}[(u_{g}\otimes u_{g})(\sigma_{j}\otimes\sigma_{j+1})( u_{g}^{\dagger}\otimes u_{g}^{\dagger})] f_{j}^{\dagger}\otimes f_{j+1}^{\dagger},\\
              &= f_{j}\otimes f_{j+1}(\sigma_{j}\otimes\sigma_{j+1}) f_{j}^{\dagger}\otimes f_{j+1}^{\dagger},\\
              &= \widetilde{f}(\sigma_{j})\widetilde{f}(\sigma_{j+1}).
       \end{aligned}
\end{align}
Therefore, the Hamiltonian $H(f)$ is invariant under the $G$-action on $f$, and hence it descends to a well-defined function on the quotient space $BG \simeq EG/G$:
\begin{equation}
       H([f]) \coloneq H(f),
\end{equation}
where $[f]$ denotes the equivalence class of $f$ under the action of $G$:
\begin{equation}
       [f] = [f'] \iff f' = f^g,
\end{equation}
for some $g\in G$.
In this way, one obtains a Hamiltonian parameterized by $BG$.

\paragraph{Transgression}
For the case of the family parameterized by $BG$, it is expected that the non-triviality takes values in
\begin{equation}
       \mathrm{H}^{4}(BG;\mathbb{Z}).
\end{equation}
However, since $BG$ is generally infinite-dimensional, it is not a convenient space to use directly as the parameter space for Hamiltonians.
To remedy this, we approximate $BG$ by a finite-dimensional manifold $\Sigma G$ and thereby construct a family of systems whose parameter space is finite-dimensional.
More precisely, we construct a map
\begin{equation}
       c: \Sigma G \to BG,
\end{equation}
and consider the pullback of the $BG$-parameterized family along this map.

Since $BG$ is the classifying space of $G$, specifying such a map $c$ amounts to constructing a principal $G$ bundle over $\Sigma G$.
Principal $G$ bundles over $\Sigma G$ can be systematically constructed by the clutching construction:
First, decompose $\Sigma G$ into the two cones $C_{+}G$ and $C_{-}G$.
Since each $C_{\pm}G$ is contractible, we take the trivial principal $G$ bundle over each cone.
A principal $G$ bundle over $\Sigma G \sim C_{+}G \cup_{G} C_{-}G$ is then determined by a gluing function on $G$
\begin{equation}
       \mathrm{cl}: G \to G
\end{equation}
called the clutching function.
The construction above can be summarized by the following isomorphisms of homotopy classes:
\begin{equation}
       \left[\Sigma G,BG\right] \cong \left[G,\Omega BG\right] \cong \left[G,G\right].
\end{equation}
In the present case, we take the clutching function to be the identity map $id_{G}:G\to G$.
We write $f_{id_{G}}:\Sigma G\to BG$ for the classifying map of this bundle.
It is known that the map $f_{id_{G}}$ induces the transgression map $\tau$ on the fourth integer cohomology:
\begin{equation}
       \tau: \mathrm{H}^{4}(BG;\mathbb{Z})\cong \mathbb{Z} \longrightarrow \mathrm{H}^{4}(\Sigma G;\mathbb{Z}) \cong \mathbb{Z}.
\end{equation}
This map is known to be an isomorphism when $G$ is a simply connected simple Lie group.
Therefore, in this case, by considering the pullback of the $BG$-parameterized family along $f_{id_{G}}$, one can detect the nontriviality of the family of gapless Hamiltonians.
For a general simple Lie group, the map is no longer an isomorphism, but it is known to be multiplication by a constant.
See Remark 6.1. in \cite{Carey:2005qv}.
In particular, it is injective, and hence it is sufficient for detecting the nontriviality of classes in $\mathrm{H}^{4}(BG;\mathbb{Z})$.

\subsection{Inflow of the higher Berry phase}

\begin{figure}[t]
    \begin{minipage}[b]{0.3\columnwidth}
        \centering
        \begin{equation*}
        \adjincludegraphics[scale=1.5,trim={-30pt 10pt 10pt 10pt},valign = c]{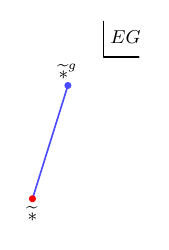}
        \end{equation*}
        \caption*{(a)}
      \end{minipage}
      \begin{minipage}[b]{0.35\columnwidth}
        \centering
        \begin{equation*}
        \adjincludegraphics[scale=1.5,trim={-5pt 10pt 10pt 10pt},valign = c]{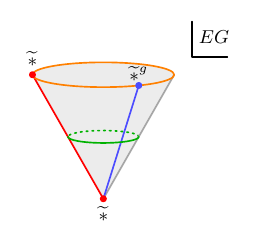}
        \end{equation*}
        \caption*{(b)}
      \end{minipage}
      \begin{minipage}[b]{0.3\columnwidth}
        \centering
        \begin{equation*}
        \adjincludegraphics[scale=1.5,trim={0pt 10pt 10pt 10pt},valign = c]{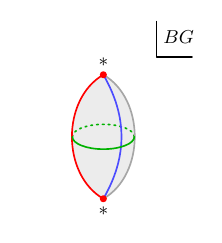}
        \end{equation*}
        \caption*{(c)}
      \end{minipage}
  
    \caption{
       A graphical description of paths in $EG$.
       (a) A principal $G$-bundle over $S^{1}$ is determined by an element $g\in G$, and a lift to $EG$ of the corresponding classifying map $S^{1}\to BG$ is realized as a path in $EG$ connecting the base point $\widetilde{\ast}$ and $\widetilde{\ast}^g$.
       (b) The image of $\Sigma G$ in $EG$ corresponding to the principal $G$-bundle over $\Sigma G$ constructed with the clutching function $id_{G}$.
       The orange part is the image of $\{\widetilde{\ast}^g\left.\right|g\in G\}$, and the red point and red lines all represent the base point $\widetilde{\ast}$.
       The points on the orange part are labeled by elements $g\in G$, and the cone is obtained by connecting each such point and the base point $\widetilde{\ast}$.
       An example is shown in the figure by the blue point and blue line.
       (c) The image of $\Sigma G$ in $BG$.
    }
    \label{fig: path_in_EG}
\end{figure}

Replacing the parameter space by $\Sigma G$ is useful not only because it provides a finite-dimensional description of $BG$, but also because it is well suited for describing the inflow of the higher Berry phase.
To see this more explicitly, we consider how $\Sigma G$ sits inside $BG$ and how it lifts to $EG$.
Since treating the case of $\Sigma G$ directly is somewhat complicated, let us first consider the simpler case of a principal $G$-bundle over $S^{1}$.
A principal $G$-bundle over $S^{1}$ is determined by the element of $G$ by which the fiber is glued after going once around the $S^{1}$.
Let $m:S^{1}\to BG\simeq EG/G$ be a classifying map corresponding to this bundle.
Then a lift of the map $\widehat{m}:S^{1}\to EG$ is a path in $EG$ connecting two points that differ by the action of $g$.
See Fig.~\ref{fig: path_in_EG}~(a).

To treat the case of $\Sigma G$, one applies the same construction to each point of $G$.
Namely, given a base point $\widetilde{\ast}\in EG$, the orbit $\{\widetilde{\ast}^g\left.\right|g\in G\}$ realizes a copy of $G$ inside $EG$.
By connecting each point of this orbit to the base point $\widetilde{\ast}$, one obtains a cone of $G$ inside $EG$.
See Fig.~\ref{fig: path_in_EG}~(b).
Since $EG$ is contractible, this interpolation is unique up to homotopy.
For an explicit construction of the path, see the next paragraph.
Since all points related by the action of $G$ are identified in $BG$, the orbit $\{\widetilde{\ast}^g\left.\right|g\in G\}$ is mapped to a single point $\ast\in BG$.
Consequently, the cone of $G$ descends to the suspension $\Sigma G$ inside $BG$. See Fig.~\ref{fig: path_in_EG}~(c).

Next, for each fixed $g\in G$, we consider a path $\gamma:[0,1]\to EG$ connecting the two points $\widetilde{\ast}$ and $\widetilde{\ast}^{g}$ in $EG$. By the $G$ symmetry of the Hamiltonian, the Hamiltonians at $\gamma(0)=\widetilde{\ast}$ and $\gamma(1)= \widetilde{\ast}^{g}$ coincide, and hence $\gamma$ defines an $S^1$-family of Hamiltonians. For this loop, let us construct a textured Hamiltonian $H^{\rm text}(g,t)$:
\begin{itemize}
       \item For all sufficiently negative sites $j$, the local terms are those of $H([\widetilde{\ast}])$, while for all sufficiently positive sites $j$, they are those of $H([\gamma(t)])$.
       \item Additional local terms with finite support near site $0$ are introduced so that the defects appearing at the interface are topological for all $t$.
\end{itemize}
Since the Hamiltonians along the path are isospectral and related by unitary transformations, the textured Hamiltonian can be easily constructed.

\begin{figure}[t]
    \begin{minipage}[b]{0.5\columnwidth}
        \centering
        \begin{equation*}
        \adjincludegraphics[scale=1.25,trim={10pt 10pt 10pt 10pt},valign = c]{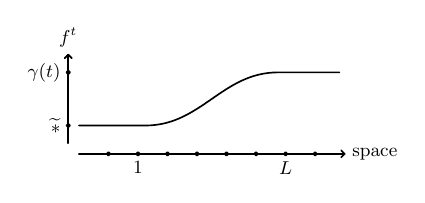}
        \end{equation*}
        \caption*{(a)}
      \end{minipage}
      \begin{minipage}[b]{0.5\columnwidth}
        \centering
        \begin{equation*}
        \adjincludegraphics[scale=1.25,trim={10pt 10pt 10pt 10pt},valign = c]{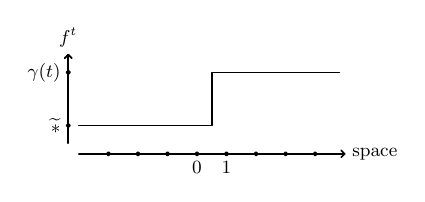}
        \end{equation*}
        \caption*{(b)}
      \end{minipage}
    \caption{
    Schematic illustration of a spatial texture.
    (a) We construct a spatially inhomogeneous system using a function $f_j^{t}$ that is equal to $\widetilde{\ast}$ for all sufficiently negative $j$ and to $\gamma(t)$ for all sufficiently positive $j$.
    Since the system is homogeneous outside the interval $[0,L]$, in the IR limit it flows to a system with a defect inserted near the origin.
    (b) An extreme kink-like texture for the profile function $f$.
    In this case, the Hamiltonian becomes a symmetry-twisted Hamiltonian, and in the IR a topological line associated with the $g$-symmetry defect emerges near the origin.
    }
    \label{fig: texture}
\end{figure}

As a simple example, let us again consider the case where the local term of the Hamiltonian is a $G$-symmetric two-body operator $\sigma_{j}\sigma_{j+1}$:
\begin{equation}
       H = \sum_{j} \sigma_{j}\sigma_{j+1}.
\end{equation}
The textured Hamiltonian depends on the choice of a profile function
\begin{equation}
       f^{t}: \mathbb{Z} \to \mathrm{Im}(\gamma)\subset EG
\end{equation}
that satisfies the boundary condition
\begin{equation}
       f_{j}^{t} = \widetilde{\ast} \;\;\; (j< -\ell), \;\;\;\;\; f_{j}^{t} = \gamma(t) \;\;\; (j> \ell),
\end{equation}
for some positive integer $\ell$.
See Fig.~\ref{fig: texture}~(a).
The corresponding textured Hamiltonian is given by
\begin{equation}
       H^{\mathrm{text.}}(g,t) \coloneq \sum_{j} \widetilde{f}_{j}^{t}(\sigma_{j})\widetilde{f}_{j+1}^{t}(\sigma_{j+1}) +
       \Delta \sum_{j}( 1 - P_{j}^{f^{t}}),
\end{equation}
where $P_{j}^{f^{t}}\coloneq \widetilde{f}^{t}_{j}(\widetilde{f}^{t}_{j})^{\dagger}$ is the projection onto the local Hilbert space at site $j$.

At $t=1$, the local terms coincide with those of $H([\widetilde{\ast}])$ for both sufficiently negative and sufficiently positive $j$.
Indeed, for sufficiently negative $j$,
\begin{equation}
       \widetilde{f}_{j}^{t=1}(\sigma_{j})\widetilde{f}_{j+1}^{t=1}(\sigma_{j+1})
       =
       \widetilde{\ast}(\sigma_{j})\;\widetilde{\ast}(\sigma_{j+1}),
\end{equation}
whereas for sufficiently positive $j$,
\begin{equation}
       \widetilde{f}_{j}^{t=1}(\sigma_{j})\widetilde{f}_{j+1}^{t=1}(\sigma_{j+1})
       =
       \widetilde{\ast}^g(\sigma_{j})\;\widetilde{\ast}^g(\sigma_{j+1})
       =
       \widetilde{\ast}(\sigma_{j})\;\widetilde{\ast}(\sigma_{j+1}).
\end{equation}
The last equality follows from the $G$ symmetry of the operator $\sigma_{j}\sigma_{j+1}$.
Thus, $H^{\mathrm{text.}}(g,t=1)$ is homogeneous everywhere except in a finite region.

Let us consider an extreme case where the texture is sharply localized between sites $0$ and $1$.
See Fig.~\ref{fig: texture}~(b).
Since a general profile function can be transformed into a kink profile function by an appropriate unitary transformation with finite support, this replacement does not affect the IR behavior.
For the kink profile function, the textured Hamiltonian at $t=1$ takes the form
\begin{equation}
       H^{\rm text.}(g,t=1)
       =
       \sum_{j\neq 0}
       \widetilde{\ast}(\sigma_{j})\;\widetilde{\ast}(\sigma_{j+1})
       +
       \widetilde{\ast}(\sigma_{0})\;\widetilde{\ast}^g(\sigma_{1})
       +
       \Delta \sum_{j}( 1 - P_{j}^{\widetilde{\ast}}),
\end{equation}
This is precisely the Hamiltonian with a $g$-symmetry twist.
Therefore, applying the above construction for every $g\in G$ in the $\Sigma G$-parameterized family produces a family of Hamiltonians with $G$-symmetry twists.

It was shown in \cite{Choi:2025ebk} that codimension-one defects in conformal field theory can carry a higher Berry phase valued in $K(\mathbb{Z};3)$.
Thus, by computing the higher Berry phase of the corresponding defect, one can detect the nontriviality of the higher Berry phase of the $\Sigma G$-parameterized family.
This amounts to detecting the nontriviality of the $\Sigma G$-family via the suspension isomorphism
\begin{equation}
       \mathrm{H}^{4}(\Sigma G;\mathbb{Z}) \cong \mathrm{H}^{3}(G;\mathbb{Z}).
\end{equation}

\paragraph{Explicit construction of the interpolation}

We have shown that the $G$-orbit of the base point $\widetilde{\ast}$ admits an interpolation inside $EG$.
Since $EG$ is contractible, such an interpolation is unique up to homotopy.
Nevertheless, constructing an explicit interpolation is useful for giving an explicit construction of the Hamiltonian.
Let us construct such an interpolation explicitly inside $EG$.

We first consider the image of the base point $\widetilde{\ast}\in EG$ and choose a basis of the $d$-dimensional vector space as follows:
\begin{equation}
       \widetilde{\ast}: \mathbb{C}^{d} \hookrightarrow \mathbb{C}^{d} \oplus \text{(others)}: v \mapsto (v,0).
\end{equation}
With this choice, the $G$-orbit of $\widetilde{\ast}$ is given by
\begin{equation}
       \widetilde{\ast}^g: \mathbb{C}^{d} \hookrightarrow \mathbb{C}^{d} \oplus \text{(others)}: v \mapsto (u_{g}v,0).
\end{equation}
We wish to construct a homotopy that collapses this $G$-orbit to the base point $\widetilde{\ast}$ uniformly.
A naive choice of interpolation would be, for each point $\widetilde{\ast}^g$, to consider
\begin{equation}
       \widetilde{\ast}^g(t): \mathbb{C}^{d} \hookrightarrow \mathbb{C}^{d} \oplus \text{(others)}: v \mapsto (tu_{g}v+(1-t)v,0).
\end{equation}
However, since this map is not isometric, it does not define an interpolation inside $EG$.
To remedy this, we choose an additional copy of $\mathbb{C}^{d}$ in the orthogonal complement and introduce the following embedding:
\begin{align}
       \begin{aligned}
              \widetilde{\ast}: \mathbb{C}^{d} \hookrightarrow \mathbb{C}^{d} \oplus \mathbb{C}^{d} \oplus \text{(others)}: v \mapsto (v,0,0),\\
              \widetilde{\ast}': \mathbb{C}^{d} \hookrightarrow \mathbb{C}^{d} \oplus \mathbb{C}^{d} \oplus \text{(others)}: v \mapsto (0,v,0).   
       \end{aligned}
\end{align}
We then define an interpolation of $\widetilde{\ast}^g$ by
\begin{equation}
       \gamma(g,t)\coloneq \begin{cases}
              \cos(\pi t)\; \widetilde{\ast} + \sin(\pi t)\; \widetilde{\ast}' & (0\leq t\leq \frac{1}{2})\\
              \cos\left(\pi t-\frac{\pi}{2}\right) \widetilde{\ast}' + \sin\left(\pi t-\frac{\pi}{2}\right) \widetilde{\ast}^{g} & (\frac{1}{2}\leq t\leq 1)
       \end{cases}.
\end{equation}
This map is an embedding for every value of the parameters.
Indeed, for $0\leq t\leq \frac{1}{2}$, we have
\begin{equation}
       \abs{\gamma(g,t)(v)}^{2} = \cos(\pi t)^{2}\abs{v}^{2} + \sin(\pi t)^{2}\abs{v}^{2} = \abs{v}^{2},
\end{equation}
whereas for $\frac{1}{2}\leq t\leq 1$, we have
\begin{equation}
       \abs{\gamma(g,t)(v)}^{2} = \cos\left(\pi t-\frac{\pi}{2}\right)^{2}\abs{v}^{2} + \sin\left(\pi t-\frac{\pi}{2}\right)^{2}\abs{u_{g}v}^{2} = \abs{v}^{2}.
\end{equation}
It follows that the above construction gives an embedding for all $t$ and $g$.

\paragraph{Finite-dimensional approximation of $BG$}

Although $\Sigma G$ is a finite-dimensional space, each Hamiltonian has an infinite-dimensional local Hilbert space.
However, this is not essential: by taking a finite-dimensional approximation of $BG$, the existence of a Hamiltonian with finite-dimensional local Hilbert space is guaranteed from the viewpoint of homotopy theory.
We explain this point below.

By Whitehead's theorem, if $e:Y \to Z$ is an $n$-equivalence, then for any CW complex $X$, the induced map
\begin{equation}
       e_{\ast}:\left[X,Y\right] \to \left[X,Z\right]
\end{equation}
is a bijection when $\dim X< n$ and a surjection when $\dim X= n$.
See, for example, Chapter 9, Sec. 3 of Ref.~\cite{May1999}.
Here, $e:Y \to Z$ being an $n$-equivalence means that the induced map on based homotopy groups
\begin{equation}
       e_{\ast}:\pi_{k}(Y,y) \to \pi_{k}(Z,e(y))
\end{equation}
is injective for $k<n$ and surjective for $k\leq n$.

The spaces $EG$ and $BG$ are defined as the inductive limits of the following spaces:
\begin{equation}
       EG_{N} \coloneq V_{d,N}(\mathbb{C}), \quad BG_{N} \coloneq V_{d,N}(\mathbb{C})/G.
\end{equation}
Thus, there are natural embeddings
\begin{equation}
       EG_{N} \hookrightarrow EG
\end{equation}
and, by passing to the quotient,
\begin{equation}
       BG_{N} \hookrightarrow BG.
\end{equation}
We show that this map is a $2(N-d)$-equivalence.

First, note that $EG_{N}$ can be identified with the pullback $BG_{N}\times_{BG} EG \coloneq \{([f],e) \in BG_{N}\times EG\left.\right| [f] = [e] \in BG\}$.
Indeed, by definition, there exists an element $g\in G$ such that $e=f^{g}$.
Since $EG_{N}$ is closed under the action of $G$, $f^{g}$ is an element of $EG_{N}$, and therefore $([f],e)=([e],e)$.
Thus, the homotopy pullback is homeomorphic to $EG_{N}$ through the map $([e],e)\mapsto e$.
Since $EG$ is contractible and $EG\to BG$ is a fibration, $EG_{N}$ gives a model for the homotopy fiber of $BG_{N} \to BG$.

For a homotopy fiber, there is a long exact sequence of homotopy groups:
\begin{equation}\label{eq: long exact sequence}
       \cdots \to \pi_{n}(EG_{N}) \to \pi_{n}(BG_{N}) \to \pi_{n}(BG) \to \pi_{n-1}(EG_{N})\to \cdots.
\end{equation}
The finite-dimensional manifold $EG_{N}$ is $2(N-d)$-connected, that is,
\begin{equation}
              \pi_{k}(EG_{N}) = 0, \quad (k\leq 2(N-d)).
\end{equation}
It therefore follows from the long exact sequence \eqref{eq: long exact sequence} that
\begin{equation}
       \pi_{k}(BG_{N}) \cong \pi_{k}(BG), \quad (k\leq 2(N-d)).
\end{equation}
Hence $BG_{N}$ and $BG$ are $2(N-d)$-equivalent.
By Whitehead's theorem, the map
\begin{equation}
       \left[X,BG_{N}\right] \to \left[X,BG\right]
\end{equation}
is therefore a bijection when $\dim X<2(N-d)$.

Since the dimension of $\Sigma G$ is $\dim G +1$, if $\dim G +1 < 2(N-d)$, then
\begin{equation}
       \left[\Sigma G,BG_{N}\right] \cong \left[\Sigma G,BG\right].
\end{equation}
Thus, it suffices to embed into a space with $N>\frac{\dim G + 1}{2}+d$.
For example, when $G=SU(2)$ and $d=2$, we have $N>4$, so taking $N=5$ is sufficient.

\section{Conclusion and discussion}

In this paper, we point out a topological nontriviality that can arise in families of $1+1$-dimensional critical systems and conjecture that an $X$-family of critical systems can carry a nontrivial class in $\mathrm{H}^{4}(X;\mathbb{Z})$.
In particular, we propose a general construction, which we call symmetry interpolation, that takes an onsite $G$-symmetric model as input and produces $BG$- and $\Sigma G$-parameterized families of models.
For the $\Sigma G$-parameterized family, we further construct a textured Hamiltonian along the suspension direction and characterize the nontriviality of the family in terms of a pump of defects.
Finally, we formulate a higher Berry invariant associated with the defects and use it to demonstrate the nontriviality of the family of critical systems.

One future direction is to define a higher Berry invariant that can be computed directly for an $X$-family of critical systems.
In this paper, we have used the pumped defect to show the nontriviality of the family of critical systems.
However, the defect pump approach requires $X\simeq \Sigma Y$ for some space $Y$.
Therefore, this approach cannot be applied when $X$ is not a suspension of another space, as in the cases $X=\mathbb{C}P^{n},\mathbb{R}P^{n}$.

Another future direction is to establish the existence of textured Hamiltonians.
In this paper, we have constructed textured Hamiltonians by spatially connecting Hamiltonians in a parameterized family, with the interactions supported around the interface tuned so that the transmission coefficient is equal to $1$.
When the family of Hamiltonians is generated by conjugation with local unitary operators, such interface interactions can be easily constructed.
However, their existence is not guaranteed for a general parameterized family, as illustrated by the Ising example.
For rational CFTs, where the number of operators that generate deformations of an invertible topological defect is finite, we expect that the transmission coefficient can be made equal to $1$ by appropriately tuning the interface couplings.
Establishing a general proof of this expectation remains an open problem.

\section*{Acknowledgments}

The authors thank Yichul Choi, Dominic Else, Kansei Inamura, Nick Jones,  Abhishodh Prakash, Ryan Thorngren, Xueda Wen for helpful discussions and comments.
We are particularly grateful to Nick Jones and Abhishodh Prakash for organizing the workshop ``Topological Families 2026'' at St John's College, Oxford, and all the participants for stimulating discussions and valuable feedback.
This work was supported in part by the RIKEN Pioneering Project "Mathematical foundation of quantum information".

\noindent
{\it AI disclosure}: 
The authors used ChatGPT 6.3 Astra to improve the grammar of the manuscript and search for references.
ChatGPT was also used to check the mathematical arguments in the paragraphs entitled ``Finite-dimensional approximation of $BG$''.

\appendix

\section{Alternative argument for the nontriviality of the family of critical Ising models}
\label{sec: alternative construction}

We now present an alternative argument for the nontriviality of the family of critical Ising models.
Rather than using the $\mathbb{Z}_{2}$ topological-line pump, we relate the problem to a gapped $\mathbb{Z}_{2}$-symmetric family.
The idea is to introduce a $\mathbb{Z}_{2}$-symmetry-preserving perturbation that opens a gap in the critical Ising model.
This allows us to construct an $S^{1}$-family of $\mathbb{Z}_{2}$-symmetric gapped systems.
Suppose that this gapped family is nontrivial as a $\mathbb{Z}_{2}$-symmetric $S^{1}$-family, namely that it realizes a Thouless pump of $\mathbb{Z}_{2}$ charge.
Then the original family of critical Ising models must also be nontrivial.
Indeed, if the family of critical Ising models were contractible, there would exist a $D^{2}$-family of critical Ising systems whose boundary is the given $S^{1}$-family.
Applying the same symmetry-preserving perturbation throughout the disk would then produce a $D^{2}$-family of gapped systems, contradicting the assumption that the corresponding $S^{1}$-family of gapped systems is nontrivial.
Although such a perturbation does not necessarily exist for an arbitrary family of critical theories, it does exist for the family of critical Ising models considered here.
We can therefore establish its nontriviality through this argument.

Let us now construct this explicitly.
A gap can be opened in the critical Ising model by adding the following $\mathbb{Z}_{2}$-symmetry-preserving perturbation:
\begin{equation}
       H_{\rm Ising}(\delta_{x}) = -\sum_{j} Z_{j}Z_{j+1} - \sum_{j} X_{j} - \delta_{x}\sum_{j} X_{j},
\end{equation}
with $\abs{\delta_{x}}\leq 1$.
For $\delta_{x}>0$, the ground state is unique and gapped, whereas for $\delta_{x}<0$, the ground state is twofold degenerate and gapped.
We apply the same perturbation uniformly to the family of critical Ising models in Eq.~\eqref{eq: Ising family}:
\begin{equation}
       H_{\rm Ising}(\theta,\delta_{x}) = -\sum_{j} Z_{j}^{\theta}Z_{j+1}^{\theta} - \sum_{j} X_{j} - \delta_{x}\sum_{j} X_{j}.
\end{equation}
First consider the case $\delta_{x}>0$.
The ground state is unique, and in the limit of large positive $\delta_{x}$ it becomes a product state.
Therefore, this family cannot realize a nontrivial pump.
Now consider $\delta_{x}<0$.
In this case, the ground state is twofold degenerate.
In particular, at $\delta_{x}=-1$, the Hamiltonian reduces to
\begin{equation}
       -\sum_{j} Z_{j}^{\theta}Z_{j+1}^{\theta}.
\end{equation}
As $\theta$ is varied from $0$ to $2\pi$, the two degenerate ground states are exchanged.
Consequently, they form a nontrivial $\mathbb{Z}_{2}$ bundle over $S^{1}$.
Physically, this corresponds to a Thouless pump of domain walls\cite{Manjunath:2026ezp}.
Hence, the resulting $S^{1}$-family of $\mathbb{Z}_{2}$-symmetric gapped systems is nontrivial.
It then follows that the original family of critical Ising models is also nontrivial.

\section{Higher Berry Phase for Conformal Defects}
\label{sec: defect higher berry phase}

\paragraph{Higher Berry phase for conformal boundary conditions}
Here we review the definition of the higher Berry phase for conformal boundary conditions introduced in \cite{Choi:2025ebk}.
A conformal boundary condition in a CFT is defined by a boundary condition that preserves energy conservation
\begin{equation}
       (T(z) - \overline{T}(\bar{z}))\left.\right|_{\rm bdy.} = 0,       
\end{equation}
and a physical boundary condition is further required to satisfy the Cardy condition\cite{Cardy:1989ir,Cardy:2004hm}.
In what follows, we use the term boundary condition only for conformal boundary conditions that satisfy the Cardy condition.
Given two boundary conditions $B_{\alpha},B_{\beta}$, one can consider a boundary condition changing operator (bcco) $\psi_{\alpha\beta}$ between them\cite{Cardy:1986gw, Cardy:1989ir}.
The spectrum of such operators can be read off from the spectrum of the Hamiltonian on a strip with boundary conditions $B_{\alpha},B_{\beta}$ imposed at its two boundaries.
For simplicity, we assume below that, for any pair of boundary conditions $B_{\alpha},B_{\beta}$, the bcco between them is unique.

\begin{figure}[t]
    \begin{minipage}[b]{0.5\columnwidth}
        \centering
        \begin{equation*}
        \adjincludegraphics[scale=1.5,trim={10pt 10pt 10pt 20pt},valign = c]{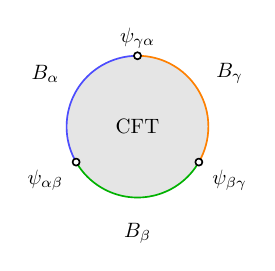}
        \end{equation*}
        \caption*{(a)}
      \end{minipage}
      \begin{minipage}[b]{0.5\columnwidth}
        \centering
        \begin{equation*}
        \adjincludegraphics[scale=1.5,trim={10pt 17pt 10pt 20pt},valign = c]{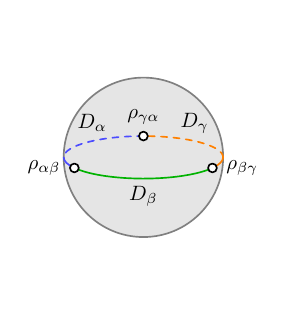}
        \end{equation*}
        \caption*{(b)}
      \end{minipage}
  
    \caption{
       Schematic illustration of the three-point correlation functions of bccos and dcos used to compute the higher Berry phases for boundary conditions and defects, respectively.
       (a) To compute the higher Berry phase for boundary conditions, the boundary of the disc is divided into three regions, with a different boundary condition imposed on each region.
       Bccos are inserted at the points where the boundary condition changes.
       (b) To compute the higher Berry phase for defects, the equator of the sphere is divided into three regions, with a different defect inserted along each region.
       Dcos are inserted at the points where the defect changes.
    }
    \label{fig: defect_HBP}
\end{figure}

Let $B_{\ast}$ be a reference boundary condition, and consider three boundary conditions $B_{\alpha},B_{\beta},B_{\gamma}$ obtained from $B_{\ast}$ by exactly marginal deformations.
We denote the corresponding boundary condition changing operators by $\psi_{\alpha\beta},\psi_{\beta\gamma},\psi_{\gamma\alpha}$ and their conformal dimensions by $\Delta_{\alpha\beta},\Delta_{\beta\gamma},\Delta_{\gamma\alpha}$, respectively.
We impose the three boundary conditions along the boundary of the disc, with the boundary condition changing from $B_{\alpha}$ to $B_{\beta}$, from $B_{\beta}$ to $B_{\gamma}$, and from $B_{\gamma}$ to $B_{\alpha}$ at the three points $\theta_{1},\theta_{2},\theta_{3}$, respectively.
The corresponding boundary condition changing operators $\psi_{\alpha\beta},\psi_{\beta\gamma},\psi_{\gamma\alpha}$ are inserted at these points (Fig.~\ref{fig: defect_HBP}~(a)).
Their three-point function on the disc takes the form
\begin{align}
       \begin{aligned}
       &\langle \psi_{\alpha\beta}(\theta_{1})\psi_{\beta\gamma}(\theta_{2})\psi_{\gamma\alpha}(\theta_{3}) \rangle\\
       &=
       g_{\ast}\; c(\alpha,\beta,\gamma) \left[2\sin\left(\frac{\theta_{2}-\theta_{1}}{2}\right)\right]^{-\Delta_{\alpha \beta \gamma }} \left[2\sin\left(\frac{\theta_{3}-\theta_{2}}{2}\right)\right]^{-\Delta_{\beta \gamma \alpha }} \left[2\sin\left(\frac{\theta_{3}-\theta_{1}}{2}\right)\right]^{-\Delta_{\gamma \alpha \beta }},
       \end{aligned}
\end{align}
where $g_{\ast}$ is the $g$-function of the reference boundary condition \cite{Affleck:1991tk}, $c(\alpha,\beta,\gamma)$ is a complex number and $\Delta_{\alpha \beta \gamma } \coloneq \Delta_{\alpha \beta } + \Delta_{\beta \gamma } - \Delta_{\gamma \alpha }$.
The quantity $c(\alpha,\beta,\gamma)$ is referred to as the inner product of the three boundary conditions, or the triple inner product\cite{OR23,Choi:2025ebk}:
\begin{equation}
       \braket{B_{\alpha},B_{\beta},B_{\gamma}} \coloneq c(\alpha,\beta,\gamma).
\end{equation}
Let us now consider a continuous family of boundary conditions $B_{\alpha}$ parameterized by a space $X$.
Using the triple inner product, one can define a 2-form connection and a 3-form curvature as
\begin{equation}
       \mathcal{B} \coloneq -i\braket{B_{\alpha},dB_{\alpha},\wedge dB_{\alpha}}, \qquad
       \mathcal{H} \coloneq d\mathcal{B}.
\end{equation}
Here, $d$ denotes the exterior derivative on the parameter space $X$.
We refer to $\mathcal{B}$ and $\mathcal{H}$ as the higher Berry connection and higher Berry curvature, respectively.
Thus, the 2-form connection can be computed perturbatively by evaluating the triple inner product for three slightly different boundary conditions (Fig.~\ref{fig: defect_HBP}~(a)).

The above calculation simplifies when a continuous family of boundary conditions is generated by the action of a continuous symmetry.
As a concrete example, consider a continuous family of boundary conditions in the $SU(2)_{k}$ WZW model.
A continuous family of Cardy states is known to be obtained as
\begin{equation}
       \ket{B_{g}} = U_{g} \ket{B_{0}},
\end{equation}
where
\begin{equation}
       U_{g} \coloneq \exp\left(i\omega^{a} \int_{0}^{2\pi} \frac{d\theta}{2\pi} J^{a}(\theta)\right),
\end{equation}
where $g = \exp(i\omega^{a}T^{a}) \in SU(2)$, and $\ket{B_{0}}$ is a Cardy state corresponding to the identity representation\cite{Green:1995ga,Recknagel:1997sb,Recknagel_1999}.
In this case, the three-point function of the bccos can be computed using a modulated defect operator of the form
\begin{equation}
       \bra{0}\exp\left[i\int_{0}^{2\pi}d\theta (\omega^{a} + \delta\omega^{a}(\theta))J^{a}(\theta)\right]\ket{B_{0}}
\end{equation}
where $\delta\omega^{a}(\theta)$ represents a small fluctuation around $g$:
\begin{equation}
       \delta\omega^{a}(\theta) = \begin{cases}
              \delta\omega^{a}_{1}, & \theta_{1} < \theta \leq \theta_{2},\\
              \delta\omega^{a}_{2}, & \theta_{2} < \theta \leq \theta_{3},\\
              \delta\omega^{a}_{3}, & 0<\theta\leq\theta_{1},\;\theta_{3} < \theta \leq 2\pi.
       \end{cases}
\end{equation}
By evaluating this quantity perturbatively, one can obtain the higher Berry connection and the higher Berry curvature.
The resulting higher Berry curvature is found to coincide with the WZ term at level $k$:
\begin{equation}
       \mathcal{H} = \frac{k}{12\pi}\mathrm{tr}(g^{-1}dg \wedge g^{-1}dg \wedge g^{-1}dg).
\end{equation}
In particular, its integral over the parameter space $SU(2)\simeq S^{3}$ is quantized to $k$:
\begin{equation}
       \frac{1}{2\pi}\int_{SU(2)}\mathcal{H} = k.
\end{equation}

\paragraph{Higher Berry phase for conformal defects}
This construction can be generalized to define a higher Berry phase for conformal defects.
Let $D_{\ast}$ be a reference boundary condition, and consider three boundary conditions $D_{\alpha},D_{\beta},D_{\gamma}$ obtained from $D_{\ast}$ by exactly marginal deformations.
We denote the corresponding defect changing operators (dcos) by $\rho_{\alpha\beta},\rho_{\beta\gamma},\rho_{\gamma\alpha}$ and their conformal dimensions by $\Delta_{\alpha\beta},\Delta_{\beta\gamma},\Delta_{\gamma\alpha}$, respectively.
We place the conformal defects along a circle on the sphere, with the defect type changing from $D_{\alpha}$ to $D_{\beta}$, from $D_{\beta}$ to $D_{\gamma}$, and from $D_{\gamma}$ to $D_{\alpha}$ at the three points $\theta_{1},\theta_{2},\theta_{3}$, respectively.
The corresponding defect changing operators $\rho_{\alpha\beta},\rho_{\beta\gamma},\rho_{\gamma\alpha}$ are inserted at these points.
See Fig.~\ref{fig: defect_HBP}~(b).
Analogously to the case of bccos, their three-point function takes the form
\begin{align}
       \begin{aligned}
              &\langle \rho_{\alpha\beta}(\theta_{1})\rho_{\beta\gamma}(\theta_{2})\rho_{\gamma\alpha}(\theta_{3}) \rangle\\
              &=
              g_{\ast}\; c(\alpha,\beta,\gamma) \left[2\sin\left(\frac{\theta_{2}-\theta_{1}}{2}\right)\right]^{-\Delta_{\alpha \beta \gamma }} \left[2\sin\left(\frac{\theta_{3}-\theta_{2}}{2}\right)\right]^{-\Delta_{\beta \gamma \alpha }} \left[2\sin\left(\frac{\theta_{3}-\theta_{1}}{2}\right)\right]^{-\Delta_{\gamma \alpha \beta }},       
       \end{aligned}
\end{align}
where $g_{\ast}$ is the defect $g$-function of the reference defect.
We can therefore define a triple inner product for conformal defects by
\begin{equation}
       \braket{D_{\alpha},D_{\beta},D_{\gamma}} \coloneq c(\alpha,\beta,\gamma).
\end{equation}
This in turn allows us to define a 2-form connection and a 3-form curvature:
\begin{equation}
       \mathcal{B} \coloneq -i\braket{D_{\alpha},dD_{\alpha},\wedge dD_{\alpha}}, \qquad
       \mathcal{H} \coloneq d\mathcal{B}.
\end{equation}
Thus, the 2-form connection can be computed perturbatively by evaluating the sphere partition function with three slightly different conformal defects inserted.
As in the boundary case, the calculation of the higher Berry phase simplifies when the family consists of conformal defects generated by the action of a continuous symmetry.

\section{Smooth Interface in the Ising Model}
\label{sec: Smooth Interface in the Ising Model}

In Sec.~\ref{sec: Ising family}, we mainly considered an $S^1$-family generated by rotations about the $X$-axis. To construct a textured Hamiltonian, we need to connect two Hamiltonians with different parameters in such a way that a topological defect emerges at the interface in the IR limit.
When the deformation is implemented by local unitary transformations, the interface terms can be chosen in a straightforward manner.
In this section, for any $S^1$-family in the plane shown in Fig.~\ref{fig: Ising phase diagram}, we establish the existence of a textured Hamiltonian.
In particular, since deformations along the $\theta$ direction are realized by unitary transformations, it suffices to establish a textured Hamiltonian along the $s$ direction.

The transmission coefficient of a conformal defect in CFT was originally defined in terms of the expectation value of the stress-energy tensor in a system with an interface\cite{Quella:2006de}.
The relation between this coefficient and the energy transmission coefficient in wave-packet scattering was subsequently studied in \cite{Meineri:2019ycm}, and in particular, for free Majorana fermion systems, the transmission coefficient obtained from the single-particle scattering problem is known to coincide with the transmission coefficient of the corresponding defect in CFT.
In this section, we map the Ising model to a free Majorana system via the Jordan-Wigner transformation and solve the corresponding scattering problem to find interface interactions for which the transmission coefficient is equal to $1$.

\paragraph{Free Propagation}
We set $\theta=0$ for simplicity and consider an infinite system to study the scattering problem.
Under the Jordan-Wigner transformation
\begin{equation}
       a_{j} = \left(\prod_{k<j} X_{k}\right) Z_{j}, \qquad b_{j} = \left(\prod_{k<j} X_{k}\right) Y_{j},
\end{equation}
the Hamiltonian in Eq.~\eqref{eq: Ising family} can be mapped to a Majorana fermion model
\begin{equation}
       H_{\rm Ising}^{f}(s) = -i\sum_{j,k} a_{j} (Q_{s})_{j,k} b_{k},
\end{equation}
where $a_{j},b_{j}$ are Majorana fermion operators, and $Q_{s}$ is a matrix that depends on the parameter $s$, with elements given by
\begin{equation}
       (Q_{s})_{j,j+1} = -\frac{1-s}{2}, \;\; (Q_{s})_{j,j-1} = -\frac{1+s}{2}, \;\; (Q_{s})_{j,j} = 1, \;\; (Q_{s})_{j,k} = 0 \;\; (|j-k|>1).
\end{equation}
We define the creation operator for quasiparticles with energy $E$ as
\begin{equation}
       d^{\dagger}(E) = \sum_{j} \left( u_{j}(E) a_{j} + v_{j}(E) b_{j} \right).
\end{equation}
The corresponding single-particle eigenvalue equations are
\begin{equation}
       -2iQ_{s}\cdot \vec{v} = E \vec{u}, \;\; 2iQ_{s}^{T}\cdot \vec{u} = E \vec{v}.
\end{equation}
or equivalently,
\begin{align}\label{eq: single particle eigenvalue equation}
       \begin{aligned}
       E u_{j} &= -2i \left( v_{j}-\frac{1+s}{2}v_{j-1} - \frac{1-s}{2} v_{j+1} \right),\\
       E v_{j} &= 2i \left( u_{j} - \frac{1+s}{2} u_{j+1} - \frac{1-s}{2} u_{j-1} \right).
       \end{aligned}
\end{align}
By translational symmetry, we can take $u_{j}=z(E)^{j}U, v_{j}=z(E)^{j}V$ for some $z(E) \in \mathbb{C}$.
The eigenvalue equations then reduce to
\begin{equation}
       E \left(
              \begin{array}{c}
                            U\\
                            V
              \end{array}
       \right)
       =
       2i
       \begin{pmatrix}
              0 & -1+\frac{z(E)+z(E)^{-1}}{2} -s\frac{z(E)-z(E)^{-1}}{2}\\
              1-\frac{z(E)+z(E)^{-1}}{2} -s\frac{z(E)-z(E)^{-1}}{2} & 0
       \end{pmatrix}
       \left(
              \begin{array}{c}
                            U\\
                            V
              \end{array}
       \right).
\end{equation}
We are interested in the low-energy regime, that is, small $E>0$.
The above equation is a quartic equation for $z(E)$ and, for a fixed $E$ in this regime, it yields plane-wave solutions $z(E)= e^{\pm ik(E)}$ and two additional solutions $z(E)=\rho_{s,\ell}(E),\rho_{s,r}(E)$ satisfying $\abs{\rho_{s,\ell}(E)}>1,\abs{\rho_{s,r}(E)}<1$.\footnote{
       Strictly speaking, the equation becomes singular at $s=1$, where the characteristic equation reduces to a quadratic equation.
       As a result, the solutions corresponding to $\rho_{s,\ell}(E)$ and $\rho_{s,r}(E)$ disappear at $s=1$.
       When solving the scattering problem for the system with an interface later, we consider the region $j\leq0$, where the decaying solution is square-integrable.
       This solution provides an additional degree of freedom for matching the solutions across the interface transparently.
       Although this solution is absent at $s=1$, the single-particle eigenvalue equation \eqref{eq: single particle eigenvalue equation} simplifies, and the equations for $j\leq-1$ leave $v_{0}$ undetermined.
       Similarly, the equations for $j\geq1$ leave $u_{1}$ undetermined.
       As we will mention below, these undetermined variables provide the degrees of freedom needed to solve the matching equations at the interface for $s=1$.
}
We denote the corresponding eigenvectors by $\psi_{s,\pm}(E)$, $\chi_{s,\ell}(E)$, and $\chi_{s,r}(E)$, respectively.
Although these eigenvectors and eigenvalues can be obtained explicitly, we will only need their asymptotic forms in the limit $E\to0$:
\begin{equation}\label{eq: asymptotic form of eigenvectors}
       \psi_{s,\pm}(E) \to \left(
              \begin{array}{c}
                     1\\
                     \pm1
              \end{array}
       \right), \;\; 
       \chi_{s,\ell}(E) \to \left(
              \begin{array}{c}
                     0\\
                     1
              \end{array}
       \right),
        \;\; 
       \chi_{s,r}(E) \to \left(
              \begin{array}{c}
                     1\\
                     0
              \end{array}
       \right),
\end{equation}
and 
\begin{equation}
       \rho_{s,\ell}(E) \to \frac{1+s}{1-s}, \;\;
       \rho_{s,r}(E) \to \frac{1-s}{1+s}.
\end{equation}
Since the solutions with $\abs{z(E)}\neq1$ are not square-integrable in the infinite system, we restrict our attention to the plane-wave solutions $z(E)= e^{\pm ik(E)}$.
Substituting $u_{j}=e^{ik(E)j}U, v_{j}=e^{ik(E)j}V$, we obtain
\begin{equation}
       E \left(
              \begin{array}{c}
                            U\\
                            V
              \end{array}
       \right)
       =
       \begin{pmatrix}
              0 & 2s\sin(k(E))-2i(1-\cos(k(E)))\\
              2s\sin(k(E))+2i(1-\cos(k(E))) & 0
       \end{pmatrix}
       \left(
              \begin{array}{c}
                            U\\
                            V
              \end{array}
       \right).
\end{equation}
The dispersion relation is therefore given by
\begin{equation}\label{eq: dispersion}
       E = \pm 2\sqrt{(1-\cos(k(E)))^{2}+s^{2}\sin^{2}(k(E))}.
\end{equation}
Since the dispersion relation depends on $s$, we will henceforth write $k_{s}(E)$ to make this dependence explicit.

\paragraph{Scattering Problem}
Next, we consider a system with an interface between two regions, with interaction parameters $s$ for $j\leq0$ and $t$ for $j\geq1$.
More precisely, we define the matrix $Q_{s,t}$ as
\begin{equation}
       (Q_{s,t} f)_{j} = \begin{cases}
              (Q_{s} f)_{j}, & j\leq -1,\\
              h_{0}f_{0} - \frac{1+s}{2}f_{-1} -J_{Y} f_{1}, & j=0,\\
              h_{1}f_{1} - J_{Z}f_{0} - \frac{1-t}{2}f_{2}, & j=1,\\
              (Q_{t} f)_{j}, & j\geq 2,
       \end{cases}
\end{equation}
where $h_{0},h_{1},J_{Y},J_{Z}$ are interface couplings to be determined such that the transmission coefficient of the interface is equal to $1$.
In particular, the single-particle eigenvalue equations at the interface are
\begin{align}\label{eq: eigenvalue equations at the interface}
       \begin{aligned}
              Eu_{0} &= -2i\left(h_{0}v_{0} - \frac{1+s}{2}v_{-1} - J_{Y}v_{1}\right), \;\;
              Eu_{1} = -2i\left(h_{1}v_{1} - J_{Z}v_{0} - \frac{1-t}{2}v_{2}\right), \;\;\\
              Ev_{0} &= 2i\left(h_{0}u_{0} - \frac{1-s}{2}u_{-1} - J_{Z}u_{1}\right), \;\;
              Ev_{1} = 2i\left(h_{1}u_{1} - J_{Y}u_{0} - \frac{1+t}{2}u_{2}\right).
       \end{aligned}
\end{align}

For a fixed small $E>0$, the general solution for this system takes the form
\begin{equation}
       \Psi_{j}(E) = \begin{cases}
              A(E)e^{ik_{s}(E)j}\psi_{s,+}(E) + B(E)e^{-ik_{s}(E)j}\psi_{s,-}(E) + \alpha(E)[\rho_{s,\ell}(E)]^{j}\chi_{s,\ell}(E), & j\leq 0\\
              C(E)e^{ik_{t}(E)(j-1)}\psi_{t,+}(E) + D(E)e^{-ik_{t}(E)(j-1)}\psi_{t,-}(E) + \beta(E)[\rho_{t,r}(E)]^{j-1}\chi_{t,r}(E). & j\geq 1
       \end{cases}
\end{equation}
We note that the terms involving $\chi_{s,\ell}(E)$ and $\chi_{t,r}(E)$ are exponentially decaying and square-integrable on the corresponding half-lines.\footnote{
       As discussed above, the decaying solutions disappear at $s=1$, so it may seem that the degrees of freedom associated with $\alpha(E)$ and $\beta(E)$ are lost.
       However, since $v_{0}$ remains undetermined for $j\leq0$ and $u_{1}$ remains undetermined for $j\geq1$, these degrees of freedom can still be used to solve the matching conditions at the interface.
       Thus, the general solution is obtained by replacing the third terms with $\alpha(E)\delta_{0,j}\left(\begin{array}{c} 0 \\ 1 \end{array}\right)$ and $\beta(E)\delta_{1,j}\left(\begin{array}{c} 1 \\ 0 \end{array}\right)$, respectively.
       However, since the following discussion is valid for $s=1$ with this replacement, we will not treat the $s=1$ case separately any further.
}
We now consider the scattering problem with a wave incident from the left and determine the interface couplings such that the transmission coefficient approaches $1$ in the limit $E\to0$.
To describe a wave incident from the left, we set $A(E)=1$.
We also set $D(E)=0$ so that only a transmitted wave propagates on the right.
The reflection and transmission coefficients are then given by $R(E) = \abs{B(E)}^{2}$ and $T(E) = \frac{v_{t}(E)}{v_{s}(E)}\abs{C(E)}^{2} = 1- \abs{B(E)}^{2}$, respectively.
Here, $v_{s}(E)$ and $v_{t}(E)$ are the group velocities of the plane waves in the left and right regions, respectively.
Substituting this solution into the eigenvalue equations \eqref{eq: eigenvalue equations at the interface}, we obtain a system of linear equations
\begin{equation}
       M(E) x(E) = b(E)
\end{equation}
for the unknown vector
\begin{equation}
       x(E) = \left(
              \begin{array}{c}
                     B(E)\\
                     C(E)\\
                     \alpha(E)\\
                     \beta(E)
              \end{array}
       \right),
\end{equation}
where $M(E)$ is a $4\times4$ matrix and $b(E)$ is a four-component vector.

Using Eq.~\eqref{eq: asymptotic form of eigenvectors}, the equation at $E=0$ can be obtained as
\begin{equation}
       \left(
              \begin{array}{cccc}
                     -h_0+\frac{1+s}{2} & -J_{Y} & h_0-\frac{1-s}{2} & 0\\
                     J_{Z} & h_1-\frac{1-t}{2} & -J_{Z} & 0\\
                     h_0-\frac{1-s}{2} & -J_{Z} & 0 & -J_{Z}\\
                     -J_{Y} & h_1-\frac{1+t}{2} & 0 & h_1-\frac{1-t}{2}
              \end{array}
       \right)
       \left(
              \begin{array}{c}
                     B(0)\\
                     C(0)\\
                     \alpha(0)\\
                     \beta(0)
              \end{array}
       \right)
       =
       \left(
              \begin{array}{c}
                     -h_0+\frac{1+s}{2}\\
                     J_{Z}\\
                     -h_0+\frac{1-s}{2}\\
                     J_{Y}
              \end{array}
       \right).
\end{equation}
This equation has a unique solution if and only if
\begin{equation}
       \det M(0)
       =
       -\left[
              \left(h_0-\frac{1-s}{2}\right)
              \left(h_1-\frac{1-t}{2}\right)-J_ZJ_Y
       \right]^2
       -stJ_Z^2
       \neq 0.
\end{equation}

Since it suffices to find $h_{0},h_{1},J_{Y},J_{Z}$ such that a solution with $B(0)=0$ exists, we make the ansatz $\alpha(0)=\beta(0)=0$.
The equations then imply $C(0)^{2} = \frac{s}{t}$.\footnote{
       From Eq.~\eqref{eq: dispersion}, the group velocity at $E=0$ is given by $v_{s}(0)=2s$.
       We note that the probability conservation condition $\frac{v_{t}(0)}{v_{s}(0)}\abs{C(0)}^{2}+\abs{B(0)}^{2}=1$ holds, as required.
}
Choosing $C(0) = \sqrt{\frac{s}{t}}$, we obtain
\begin{equation}
       J_Y=J_Z-\sqrt{st},\;\;
       h_0=\frac{1-s}{2}+\sqrt{\frac{s}{t}}J_Z,\;\;
       h_1=\frac{1-t}{2}+\sqrt{\frac{t}{s}}J_Z.
\end{equation}
In particular, imposing the condition $J_{Y}+J_{Z}=1$, which holds in the homogeneous system, gives
\begin{equation}
       J_Z = \frac{1+\sqrt{st}}{2},\;\;
       J_Y = \frac{1-\sqrt{st}}{2},\;\;
       h_0 = \frac{1+\sqrt{s/t}}{2},\;\;
       h_1 = \frac{1+\sqrt{t/s}}{2}.
\end{equation}
By continuity, $M(E)$ remains invertible for sufficiently small $E>0$, so a scattering solution exists and the transmission coefficient approaches $1$ in the limit $E\to0$.
Thus, returning to the Ising model, we can choose the following interactions at the interface:
\begin{equation}
       -\frac{1+\sqrt{st}}{2}Z_{0}Z_{1}-\frac{1-\sqrt{st}}{2}Y_{0}Y_{1}-\frac{1+\sqrt{s/t}}{2}X_{0}-\frac{1+\sqrt{t/s}}{2}X_{1}.
\end{equation}
We have thus established that, for a variation of $s$, there exists an interaction term that flows to a topological defect.
Therefore, by combining this with deformations along the $\theta$ direction discussed in Sec.~\ref{sec: Ising family}, we can construct a textured Hamiltonian for an arbitrary path.

\bibliography{bibliography}

\providecommand{\href}[2]{#2}\begingroup\raggedright\begin{thebibliography}{100}

\bibitem{Gu:2009dr}
Z.-C.~Gu and X.-G.~Wen, \emph{{Tensor-Entanglement-Filtering Renormalization Approach and Symmetry Protected Topological Order}}, \href{https://doi.org/10.1103/PhysRevB.80.155131}{\emph{Phys. Rev. B} {\bfseries 80} (2009) 155131} [\href{https://arxiv.org/abs/0903.1069}{{\ttfamily 0903.1069}}].

\bibitem{Pollmann:2009mhk}
F.~Pollmann, E.~Berg, A.M.~Turner and M.~Oshikawa, \emph{{Symmetry protection of topological phases in one-dimensional quantum spin systems}}, \href{https://doi.org/10.1103/PhysRevB.85.075125}{\emph{Phys. Rev. B} {\bfseries 85} (2012) 075125} [\href{https://arxiv.org/abs/0909.4059}{{\ttfamily 0909.4059}}].

\bibitem{Pollmann:2009ryx}
F.~Pollmann, A.M.~Turner, E.~Berg and M.~Oshikawa, \emph{{Entanglement spectrum of a topological phase in one dimension}}, \href{https://doi.org/10.1103/PhysRevB.81.064439}{\emph{Phys. Rev. B} {\bfseries 81} (2010) 064439} [\href{https://arxiv.org/abs/0910.1811}{{\ttfamily 0910.1811}}].

\bibitem{Chen:2010zpc}
X.~Chen, Z.-C.~Gu and X.-G.~Wen, \emph{{Classification of gapped symmetric phases in one-dimensional spin systems}}, \href{https://doi.org/10.1103/PhysRevB.83.035107}{\emph{Phys. Rev. B} {\bfseries 83} (2011) 035107} [\href{https://arxiv.org/abs/1008.3745}{{\ttfamily 1008.3745}}].

\bibitem{Chen:2011hnt}
X.~Chen, Z.-C.~Gu and X.-G.~Wen, \emph{{Complete classification of one-dimensional gapped quantum phases in interacting spin systems}}, \href{https://doi.org/10.1103/PhysRevB.84.235128}{\emph{Phys. Rev. B} {\bfseries 84} (2011) 235128} [\href{https://arxiv.org/abs/1103.3323}{{\ttfamily 1103.3323}}].

\bibitem{Chen:2011bcp}
X.~Chen, Z.-X.~Liu and X.-G.~Wen, \emph{{Two-dimensional symmetry-protected topological orders and their protected gapless edge excitations}}, \href{https://doi.org/10.1103/PhysRevB.84.235141}{\emph{Phys. Rev. B} {\bfseries 84} (2011) 235141} [\href{https://arxiv.org/abs/1106.4752}{{\ttfamily 1106.4752}}].

\bibitem{Chen:2011pg}
X.~Chen, Z.-C.~Gu, Z.-X.~Liu and X.-G.~Wen, \emph{{Symmetry protected topological orders and the group cohomology of their symmetry group}}, \href{https://doi.org/10.1103/PhysRevB.87.155114}{\emph{Phys. Rev. B} {\bfseries 87} (2013) 155114} [\href{https://arxiv.org/abs/1106.4772}{{\ttfamily 1106.4772}}].

\bibitem{Schuch:2011niz}
N.~Schuch, D.~P{\'e}rez-Garc{\'\i}a and I.~Cirac, \emph{{Classifying quantum phases using matrix product states and projected entangled pair states}}, \href{https://doi.org/10.1103/PhysRevB.84.165139}{\emph{Phys. Rev. B} {\bfseries 84} (2011) 165139} [\href{https://arxiv.org/abs/1010.3732}{{\ttfamily 1010.3732}}].

\bibitem{Schnyder:2008tya}
A.~Schnyder, S.~Ryu, A.~Furusaki and A.~Ludwig, \emph{{Classification of topological insulators and superconductors in three spatial dimensions}}, \href{https://doi.org/10.1103/PhysRevB.78.195125}{\emph{Phys. Rev. B} {\bfseries 78} (2008) 195125} [\href{https://arxiv.org/abs/0803.2786}{{\ttfamily 0803.2786}}].

\bibitem{Kitaev:2009mg}
A.~Kitaev, \emph{{Periodic table for topological insulators and superconductors}}, \href{https://doi.org/10.1063/1.3149495}{\emph{AIP Conf. Proc.} {\bfseries 1134} (2009) 22} [\href{https://arxiv.org/abs/0901.2686}{{\ttfamily 0901.2686}}].

\bibitem{Ryu:2010zza}
S.~Ryu, A.P.~Schnyder, A.~Furusaki and A.W.W.~Ludwig, \emph{{Topological insulators and superconductors: Tenfold way and dimensional hierarchy}}, \href{https://doi.org/10.1088/1367-2630/12/6/065010}{\emph{New J. Phys.} {\bfseries 12} (2010) 065010} [\href{https://arxiv.org/abs/0912.2157}{{\ttfamily 0912.2157}}].

\bibitem{Fidkowski:2009dba}
L.~Fidkowski and A.~Kitaev, \emph{{The effects of interactions on the topological classification of free fermion systems}}, \href{https://doi.org/10.1103/PhysRevB.81.134509}{\emph{Phys. Rev. B} {\bfseries 81} (2010) 134509} [\href{https://arxiv.org/abs/0904.2197}{{\ttfamily 0904.2197}}].

\bibitem{Kapustin:2014tfa}
A.~Kapustin, \emph{{Symmetry Protected Topological Phases, Anomalies, and Cobordisms: Beyond Group Cohomology}},  \href{https://arxiv.org/abs/1403.1467}{{\ttfamily 1403.1467}}.

\bibitem{Kapustin:2014dxa}
A.~Kapustin, R.~Thorngren, A.~Turzillo and Z.~Wang, \emph{{Fermionic Symmetry Protected Topological Phases and Cobordisms}}, \href{https://doi.org/10.1007/JHEP12(2015)052}{\emph{JHEP} {\bfseries 12} (2015) 052} [\href{https://arxiv.org/abs/1406.7329}{{\ttfamily 1406.7329}}].

\bibitem{Freed:2016rqq}
D.S.~Freed and M.J.~Hopkins, \emph{{Reflection positivity and invertible topological phases}}, \href{https://doi.org/10.2140/gt.2021.25.1165}{\emph{Geom. Topol.} {\bfseries 25} (2021) 1165} [\href{https://arxiv.org/abs/1604.06527}{{\ttfamily 1604.06527}}].

\bibitem{Wen:1989iv}
X.G.~Wen, \emph{{Topological Order in Rigid States}}, \href{https://doi.org/10.1142/S0217979290000139}{\emph{Int. J. Mod. Phys. B} {\bfseries 4} (1990) 239}.

\bibitem{Wen:1990zza}
X.G.~Wen and Q.~Niu, \emph{{Ground-state degeneracy of the fractional quantum Hall states in the presence of a random potential and on high-genus Riemann surfaces}}, \href{https://doi.org/10.1103/PhysRevB.41.9377}{\emph{Phys. Rev. B} {\bfseries 41} (1990) 9377}.

\bibitem{Kitaev:2005hzj}
A.~Kitaev, \emph{{Anyons in an exactly solved model and beyond}}, \href{https://doi.org/10.1016/j.aop.2005.10.005}{\emph{Annals Phys.} {\bfseries 321} (2006) 2} [\href{https://arxiv.org/abs/cond-mat/0506438}{{\ttfamily cond-mat/0506438}}].

\bibitem{Levin:2004mi}
M.A.~Levin and X.-G.~Wen, \emph{{String net condensation: A Physical mechanism for topological phases}}, \href{https://doi.org/10.1103/PhysRevB.71.045110}{\emph{Phys. Rev. B} {\bfseries 71} (2005) 045110} [\href{https://arxiv.org/abs/cond-mat/0404617}{{\ttfamily cond-mat/0404617}}].

\bibitem{Kestner:2011psh}
J.P.~Kestner, B.~Wang, J.D.~Sau and S.~Das~Sarma, \emph{{The Prediction of a Gapless Topological ''Haldane Liquid'' Phase in a One-Dimensional Cold Polar Molecular Lattice}}, \href{https://doi.org/10.1103/PhysRevB.83.174409}{\emph{Phys. Rev. B} {\bfseries 83} (2011) 174409} [\href{https://arxiv.org/abs/1011.2490}{{\ttfamily 1011.2490}}].

\bibitem{Fidkowski:2011mzm}
L.~Fidkowski, R.M.~Lutchyn, C.~Nayak and M.P.A.~Fisher, \emph{{Majorana Zero Modes in 1D Quantum Wires Without Long-Ranged Superconducting Order}}, \href{https://doi.org/10.1103/PhysRevB.84.195436}{\emph{Phys. Rev. B} {\bfseries 84} (2011) 195436} [\href{https://arxiv.org/abs/1106.2598}{{\ttfamily 1106.2598}}].

\bibitem{Ruhman:2011}
J.~Ruhman, E.G.~Dalla~Torre, S.D.~Huber and E.~Altman, \emph{{Non-local Order in Elongated Dipolar Gases}}, \href{https://doi.org/10.1103/PhysRevB.85.125121}{\emph{Phys. Rev. B} {\bfseries 85} (2012) 125121} [\href{https://arxiv.org/abs/1111.0778}{{\ttfamily 1111.0778}}].

\bibitem{Cheng:2011mes}
M.~Cheng and H.-H.~Tu, \emph{{Majorana Edge States in Interacting Two-chain Ladders of Fermions}}, \href{https://doi.org/10.1103/PhysRevB.84.094503}{\emph{Phys. Rev. B} {\bfseries 84} (2011) 094503} [\href{https://arxiv.org/abs/1106.2614}{{\ttfamily 1106.2614}}].

\bibitem{Sau:2011anc}
J.D.~Sau, B.I.~Halperin, K.~Flensberg and S.~Das~Sarma, \emph{{A Number Conserving Theory for Topologically Protected Degeneracy in One-Dimensional Fermions}}, \href{https://doi.org/10.1103/PhysRevB.84.144509}{\emph{Phys. Rev. B} {\bfseries 84} (2011) 144509} [\href{https://arxiv.org/abs/1106.4014}{{\ttfamily 1106.4014}}].

\bibitem{Kraus:2013arq}
C.V.~Kraus, M.~Dalmonte, M.A.~Baranov, A.M.~Laeuchli and P.~Zoller, \emph{{Majorana edge states in two atomic wires coupled by pair-hopping}}, \href{https://doi.org/10.1103/PhysRevLett.111.173004}{\emph{Phys. Rev. Lett.} {\bfseries 111} (2013) 173004} [\href{https://arxiv.org/abs/1302.0701}{{\ttfamily 1302.0701}}].

\bibitem{Ruhman:2014}
J.~Ruhman, E.~Berg and E.~Altman, \emph{{Topological States in a One-Dimensional Fermi Gas with Attractive Interactions}}, \href{https://doi.org/10.1103/PhysRevLett.114.100401}{\emph{Phys. Rev. Lett.} {\bfseries 114} (2015) 100401} [\href{https://arxiv.org/abs/1412.3444}{{\ttfamily 1412.3444}}].

\bibitem{Iemini:2015tha}
F.~Iemini, L.~Mazza, D.~Rossini, R.~Fazio and S.~Diehl, \emph{{Localized Majorana-like modes in a number conserving setting: An exactly solvable model}}, \href{https://doi.org/10.1103/PhysRevLett.115.156402}{\emph{Phys. Rev. Lett.} {\bfseries 115} (2015) 156402} [\href{https://arxiv.org/abs/1504.04230}{{\ttfamily 1504.04230}}].

\bibitem{Lang:2015}
N.~Lang and H.P.~B{\"u}chler, \emph{{Topological States in a Microscopic Model of Interacting Fermions}}, \href{https://doi.org/10.1103/PhysRevB.92.041118}{\emph{Phys. Rev. B} {\bfseries 92} (2015) 041118} [\href{https://arxiv.org/abs/1504.04233}{{\ttfamily 1504.04233}}].

\bibitem{Keselman:2015}
A.~Keselman and E.~Berg, \emph{{A Gapless Symmetry-Protected Topological Phase of Fermions in One Dimension}}, \href{https://doi.org/10.1103/PhysRevB.91.235309}{\emph{Phys. Rev. B} {\bfseries 91} (2015) 235309} [\href{https://arxiv.org/abs/1502.02037}{{\ttfamily 1502.02037}}].

\bibitem{Kainaris:2015}
N.~Kainaris and S.T.~Carr, \emph{{Emergent Topological Properties in Interacting One-Dimensional Systems with Spin-Orbit Coupling}}, \href{https://doi.org/10.1103/PhysRevB.92.035139}{\emph{Phys. Rev. B} {\bfseries 92} (2015) 035139} [\href{https://arxiv.org/abs/1504.05016}{{\ttfamily 1504.05016}}].

\bibitem{Scaffidi:2017}
T.~Scaffidi, D.E.~Parker and R.~Vasseur, \emph{{Gapless Symmetry Protected Topological Order}}, \href{https://doi.org/10.1103/PhysRevX.7.041048}{\emph{Phys. Rev. X} {\bfseries 7} (2017) 041048} [\href{https://arxiv.org/abs/1705.01557}{{\ttfamily 1705.01557}}].

\bibitem{Parker:2017}
D.E.~Parker, T.~Scaffidi and R.~Vasseur, \emph{{Topological Luttinger Liquids from Decorated Domain Walls}}, \href{https://doi.org/10.1103/PhysRevB.97.165114}{\emph{Phys. Rev. B} {\bfseries 97} (2018) 165114} [\href{https://arxiv.org/abs/1711.09106}{{\ttfamily 1711.09106}}].

\bibitem{Jiang:2017}
H.-C.~Jiang, Z.-X.~Li, A.~Seidel and D.-H.~Lee, \emph{{Symmetry Protected Topological Luttinger Liquids and the Phase Transition Between Them}}, \href{https://doi.org/10.1016/j.scib.2018.05.010}{\emph{Sci. Bull.} {\bfseries 63} (2018) 753} [\href{https://arxiv.org/abs/1704.02997}{{\ttfamily 1704.02997}}].

\bibitem{Thorngren:2020wet}
R.~Thorngren, A.~Vishwanath and R.~Verresen, \emph{{Intrinsically gapless topological phases}}, \href{https://doi.org/10.1103/PhysRevB.104.075132}{\emph{Phys. Rev. B} {\bfseries 104} (2021) 075132} [\href{https://arxiv.org/abs/2008.06638}{{\ttfamily 2008.06638}}].

\bibitem{Wen:2022tkg}
R.~Wen and A.C.~Potter, \emph{{Bulk-boundary correspondence for intrinsically gapless symmetry-protected topological phases from group cohomology}}, \href{https://doi.org/10.1103/PhysRevB.107.245127}{\emph{Phys. Rev. B} {\bfseries 107} (2023) 245127} [\href{https://arxiv.org/abs/2208.09001}{{\ttfamily 2208.09001}}].

\bibitem{Li:2022jbf}
L.~Li, M.~Oshikawa and Y.~Zheng, \emph{{Decorated defect construction of gapless-SPT states}}, \href{https://doi.org/10.21468/SciPostPhys.17.1.013}{\emph{SciPost Phys.} {\bfseries 17} (2024) 013} [\href{https://arxiv.org/abs/2204.03131}{{\ttfamily 2204.03131}}].

\bibitem{Li:2023knf}
L.~Li, M.~Oshikawa and Y.~Zheng, \emph{{Intrinsically/purely gapless-SPT from non-invertible duality transformations}}, \href{https://doi.org/10.21468/SciPostPhys.18.5.153}{\emph{SciPost Phys.} {\bfseries 18} (2025) 153} [\href{https://arxiv.org/abs/2307.04788}{{\ttfamily 2307.04788}}].

\bibitem{Wen:2023otf}
R.~Wen and A.C.~Potter, \emph{{Classification of 1+1D gapless symmetry protected phases via topological holography}}, \href{https://doi.org/10.1103/PhysRevB.111.115161}{\emph{Phys. Rev. B} {\bfseries 111} (2025) 115161} [\href{https://arxiv.org/abs/2311.00050}{{\ttfamily 2311.00050}}].

\bibitem{Bhardwaj:2024qrf}
L.~Bhardwaj, D.~Pajer, S.~Schafer-Nameki and A.~Warman, \emph{{Hasse diagrams for gapless SPT and SSB phases with non-invertible symmetries}}, \href{https://doi.org/10.21468/SciPostPhys.19.4.113}{\emph{SciPost Phys.} {\bfseries 19} (2025) 113} [\href{https://arxiv.org/abs/2403.00905}{{\ttfamily 2403.00905}}].

\bibitem{Wen:2024qsg}
R.~Wen, \emph{{String condensation and topological holography for 2+1D gapless SPT}},  \href{https://arxiv.org/abs/2408.05801}{{\ttfamily 2408.05801}}.

\bibitem{Wen:2025thg}
R.~Wen, \emph{{Topological Holography for 2+1-D Gapped and Gapless Phases with Generalized Symmetries}},  \href{https://arxiv.org/abs/2503.13685}{{\ttfamily 2503.13685}}.

\bibitem{Verresen:2017critical}
R.~Verresen, N.G.~Jones and F.~Pollmann, \emph{{Topology and Edge Modes in Quantum Critical Chains}}, \href{https://doi.org/10.1103/PhysRevLett.120.057001}{\emph{Phys. Rev. Lett.} {\bfseries 120} (2018) 057001} [\href{https://arxiv.org/abs/1709.03508}{{\ttfamily 1709.03508}}].

\bibitem{Verresen:2019igf}
R.~Verresen, R.~Thorngren, N.G.~Jones and F.~Pollmann, \emph{{Gapless Topological Phases and Symmetry-Enriched Quantum Criticality}}, \href{https://doi.org/10.1103/PhysRevX.11.041059}{\emph{Phys. Rev. X} {\bfseries 11} (2021) 041059} [\href{https://arxiv.org/abs/1905.06969}{{\ttfamily 1905.06969}}].

\bibitem{Cheng:2020rpl}
M.~Cheng and D.J.~Williamson, \emph{{Relative anomaly in ( 1+1 )d rational conformal field theory}}, \href{https://doi.org/10.1103/PhysRevResearch.2.043044}{\emph{Phys. Rev. Res.} {\bfseries 2} (2020) 043044} [\href{https://arxiv.org/abs/2002.02984}{{\ttfamily 2002.02984}}].

\bibitem{Yu:2021rng}
X.-J.~Yu, R.-Z.~Huang, H.-H.~Song, L.~Xu, C.~Ding and L.~Zhang, \emph{{Conformal Boundary Conditions of Symmetry-Enriched Quantum Critical Spin Chains}}, \href{https://doi.org/10.1103/PhysRevLett.129.210601}{\emph{Phys. Rev. Lett.} {\bfseries 129} (2022) 210601} [\href{https://arxiv.org/abs/2111.10945}{{\ttfamily 2111.10945}}].

\bibitem{Mondal:2023}
S.~Mondal, A.~Agarwala, T.~Mishra and A.~Prakash, \emph{{Symmetry-Enriched Criticality in a Coupled Spin-Ladder}}, \href{https://doi.org/10.1103/PhysRevB.108.245135}{\emph{Phys. Rev. B} {\bfseries 108} (2023) 245135} [\href{https://arxiv.org/abs/2309.04205}{{\ttfamily 2309.04205}}].

\bibitem{Zamolodchikov:1986gt}
A.B.~Zamolodchikov, \emph{{Irreversibility of the Flux of the Renormalization Group in a 2D Field Theory}}, {\emph{JETP Lett.} {\bfseries 43} (1986) 730}.

\bibitem{Seiberg:1988pf}
N.~Seiberg, \emph{{Observations on the Moduli Space of Superconformal Field Theories}}, \href{https://doi.org/10.1016/0550-3213(88)90183-6}{\emph{Nucl. Phys. B} {\bfseries 303} (1988) 286}.

\bibitem{Kutasov:1988xb}
D.~Kutasov, \emph{{Geometry on the Space of Conformal Field Theories and Contact Terms}}, \href{https://doi.org/10.1016/0370-2693(89)90028-2}{\emph{Phys. Lett. B} {\bfseries 220} (1989) 153}.

\bibitem{Kitaev2019UTA}
A.~Kitaev, \emph{Differential forms on the space of statistical mechanics models},  2019.
\newblock \href{https://web.ma.utexas.edu/topqft/talkslides/kitaev.pdf}{ talk at University of Texas at Austin}.

\bibitem{Kapustin:2020eby}
A.~Kapustin and L.~Spodyneiko, \emph{{Higher-dimensional generalizations of Berry curvature}}, \href{https://doi.org/10.1103/PhysRevB.101.235130}{\emph{Phys. Rev. B} {\bfseries 101} (2020) 235130} [\href{https://arxiv.org/abs/2001.03454}{{\ttfamily 2001.03454}}].

\bibitem{Hsin:2020cgg}
P.-S.~Hsin, A.~Kapustin and R.~Thorngren, \emph{{Berry Phase in Quantum Field Theory: Diabolical Points and Boundary Phenomena}}, \href{https://doi.org/10.1103/PhysRevB.102.245113}{\emph{Phys. Rev. B} {\bfseries 102} (2020) 245113} [\href{https://arxiv.org/abs/2004.10758}{{\ttfamily 2004.10758}}].

\bibitem{Wen:2021gwc}
X.~Wen, M.~Qi, A.~Beaudry, J.~Moreno, M.J.~Pflaum, D.~Spiegel, A.~Vishwanath and M.~Hermele, \emph{{Flow of higher Berry curvature and bulk-boundary correspondence in parametrized quantum systems}}, \href{https://doi.org/10.1103/PhysRevB.108.125147}{\emph{Phys. Rev. B} {\bfseries 108} (2023) 125147} [\href{https://arxiv.org/abs/2112.07748}{{\ttfamily 2112.07748}}].

\bibitem{Ohyama:2023suc}
S.~Ohyama, Y.~Terashima and K.~Shiozaki, \emph{{Discrete higher Berry phases and matrix product states}}, \href{https://doi.org/10.1103/PhysRevB.110.035114}{\emph{Phys. Rev. B} {\bfseries 110} (2024) 035114} [\href{https://arxiv.org/abs/2303.04252}{{\ttfamily 2303.04252}}].

\bibitem{OR23}
S.~Ohyama and S.~Ryu, \emph{{Higher structures in matrix product states}}, \href{https://doi.org/10.1103/PhysRevB.109.115152}{\emph{Phys. Rev. B} {\bfseries 109} (2024) 115152} [\href{https://arxiv.org/abs/2304.05356}{{\ttfamily 2304.05356}}].

\bibitem{Qi:2023ysw}
M.~Qi, D.T.~Stephen, X.~Wen, D.~Spiegel, M.J.~Pflaum, A.~Beaudry and M.~Hermele, \emph{{Charting the space of ground states with tensor networks}}, \href{https://doi.org/10.21468/SciPostPhys.18.5.168}{\emph{SciPost Phys.} {\bfseries 18} (2025) 168} [\href{https://arxiv.org/abs/2305.07700}{{\ttfamily 2305.07700}}].

\bibitem{Spiegel:2023lhv}
D.D.~Spiegel, \emph{{A C*-Algebraic Approach to Parametrized Quantum Spin Systems and Their Phases in One Spatial Dimension}}, Ph.D. thesis, Colorado U., PHYSICS, 2023.
\newblock \href{https://arxiv.org/abs/2305.07951}{{\ttfamily 2305.07951}}.

\bibitem{shiozaki2023higher}
K.~Shiozaki, N.~Heinsdorf and S.~Ohyama, \emph{{Higher Berry curvature from matrix product states}}, \href{https://doi.org/10.1103/1cbf-kxny}{\emph{Phys. Rev. B} {\bfseries 112} (2025) 035154} [\href{https://arxiv.org/abs/2305.08109}{{\ttfamily 2305.08109}}].

\bibitem{Ohyama:2024jsg}
S.~Ohyama and S.~Ryu, \emph{{Higher Berry connection for matrix product states}}, \href{https://doi.org/10.1103/PhysRevB.111.035121}{\emph{Phys. Rev. B} {\bfseries 111} (2025) 035121} [\href{https://arxiv.org/abs/2405.05327}{{\ttfamily 2405.05327}}].

\bibitem{Ohyama:2024ytt}
S.~Ohyama and S.~Ryu, \emph{{Higher Berry phase from projected entangled pair states in (2+1) dimensions}}, \href{https://doi.org/10.1103/PhysRevB.111.045112}{\emph{Phys. Rev. B} {\bfseries 111} (2025) 045112} [\href{https://arxiv.org/abs/2405.05325}{{\ttfamily 2405.05325}}].

\bibitem{Sommer:2024dtb}
O.E.~Sommer, X.~Wen and A.~Vishwanath, \emph{{Higher Berry Curvature from the Wave Function. I. Schmidt Decomposition and Matrix Product States}}, \href{https://doi.org/10.1103/PhysRevLett.134.146601}{\emph{Phys. Rev. Lett.} {\bfseries 134} (2025) 146601} [\href{https://arxiv.org/abs/2405.05316}{{\ttfamily 2405.05316}}].

\bibitem{Sommer:2024lzp}
O.E.~Sommer, A.~Vishwanath and X.~Wen, \emph{{Higher Berry curvature from the wave function. II. Locally parametrized states beyond one dimension}}, \href{https://doi.org/10.1103/PhysRevB.111.155110}{\emph{Phys. Rev. B} {\bfseries 111} (2025) 155110} [\href{https://arxiv.org/abs/2405.05323}{{\ttfamily 2405.05323}}].

\bibitem{Liu:2024ulq}
B.~Liu, J.~Zhang, S.~Ohyama, Y.~Kusuki and S.~Ryu, \emph{{Multiwavefunction overlap and multientropy for topological ground states in (2+1) dimensions}}, \href{https://doi.org/10.1103/tjcf-yryh}{\emph{Phys. Rev. B} {\bfseries 112} (2025) 125160} [\href{https://arxiv.org/abs/2410.08284}{{\ttfamily 2410.08284}}].

\bibitem{Artymowicz:2023erv}
A.~Artymowicz, A.~Kapustin and N.~Sopenko, \emph{{Quantization of the Higher Berry Curvature and the Higher Thouless Pump}}, \href{https://doi.org/10.1007/s00220-024-05026-2}{\emph{Commun. Math. Phys.} {\bfseries 405} (2024) 191} [\href{https://arxiv.org/abs/2305.06399}{{\ttfamily 2305.06399}}].

\bibitem{Geiko:2024cra}
R.~Geiko, \emph{{Parametrized topological phases in 1d and T-duality}},  \href{https://arxiv.org/abs/2412.20905}{{\ttfamily 2412.20905}}.

\bibitem{Spiegel:2025ugu}
D.D.~Spiegel, M.~Qi, D.T.~Stephen, M.~Hermele, M.J.~Pflaum and A.~Beaudry, \emph{{A Classifying Space for Phases of Matrix Product States}}, \href{https://doi.org/10.1007/s00220-025-05491-3}{\emph{Commun. Math. Phys.} {\bfseries 407} (2026) 17} [\href{https://arxiv.org/abs/2501.14241}{{\ttfamily 2501.14241}}].

\bibitem{Shiozaki:2025pyo}
K.~Shiozaki, \emph{{Equivariant parameter families of spin chains: A discrete MPS formulation}}, \href{https://doi.org/10.21468/SciPostPhys.20.1.024}{\emph{SciPost Phys.} {\bfseries 20} (2026) 024} [\href{https://arxiv.org/abs/2507.19932}{{\ttfamily 2507.19932}}].

\bibitem{Heinsdorf:2026fok}
N.~Heinsdorf and K.~Shiozaki, \emph{{Higher Berry curvature, second Chern numbers and magnetoelectric coupling in crystalline insulators}},  \href{https://arxiv.org/abs/2606.26096}{{\ttfamily 2606.26096}}.

\bibitem{Singam:2026etw}
S.~Singam, N.G.~Jones and A.~Prakash, \emph{{Textured phase diagrams of featureless insulators}}, \href{https://doi.org/10.1103/5wf2-j1lm}{\emph{Phys. Rev. B} {\bfseries 114} (2026) 305107} [\href{https://arxiv.org/abs/2605.20339}{{\ttfamily 2605.20339}}].

\bibitem{McRoberts:2026iau}
A.J.~McRoberts, J.~Crossley, C.~Hooley and J.H.~Winter, \emph{{Counting Edge Modes with the Higher Berry Curvature: A Bulk Topological Order Parameter for Quantum Spin Chains}},  \href{https://arxiv.org/abs/2607.21705}{{\ttfamily 2607.21705}}.

\bibitem{Ando:2026fib}
T.~Ando and R.~Thorngren, \emph{{Anomalies of TQFTs coupled to parameter spaces and constraints on ground-state degeneracies}},  \href{https://arxiv.org/abs/2610.42007}{{\ttfamily 2610.42007}}.

\bibitem{Prembabu:2025qvi}
S.~Prembabu, S.-H.~Shao and R.~Verresen, \emph{{Non-Invertible Interfaces Between Symmetry-Enriched Critical Phases}},  \href{https://arxiv.org/abs/2512.23706}{{\ttfamily 2512.23706}}.

\bibitem{Kitaev2013SCGP}
A.~Kitaev, \emph{On the classification of short-range entangled states},  2013.
\newblock \href{http://scgp.stonybrook.edu/video_portal/video.php?id=2010}{ talk at Simons Center for Geometry and Physics}.

\bibitem{Gaiotto:2017zba}
D.~Gaiotto and T.~Johnson-Freyd, \emph{{Symmetry Protected Topological phases and Generalized Cohomology}}, \href{https://doi.org/10.1007/JHEP05(2019)007}{\emph{JHEP} {\bfseries 05} (2019) 007} [\href{https://arxiv.org/abs/1712.07950}{{\ttfamily 1712.07950}}].

\bibitem{Inamura:2024jke}
K.~Inamura and S.~Ohyama, \emph{{1+1d SPT phases with fusion category symmetry: interface modes and non-abelian Thouless pump}},  \href{https://arxiv.org/abs/2408.15960}{{\ttfamily 2408.15960}}.

\bibitem{Choi:2025ebk}
Y.~Choi, H.~Ha, D.~Kim, Y.~Kusuki, S.~Ohyama and S.~Ryu, \emph{{Higher structures on boundary conformal manifolds: Higher Berry phase and boundary conformal field theory}}, \href{https://doi.org/10.1103/z8pw-8ckx}{\emph{Phys. Rev. D} {\bfseries 113} (2026) 106005} [\href{https://arxiv.org/abs/2507.12525}{{\ttfamily 2507.12525}}].

\bibitem{Wen:2025xka}
X.~Wen, \emph{{Space of conformal boundary conditions from the view of higher Berry phase: Flow of Berry curvature in parametrized BCFTs}},  \href{https://arxiv.org/abs/2507.12546}{{\ttfamily 2507.12546}}.

\bibitem{Choi:2026ljv}
Y.~Choi, \emph{{Higher connection in open string field theory}}, \href{https://doi.org/10.1007/JHEP05(2026)223}{\emph{JHEP} {\bfseries 05} (2026) 223} [\href{https://arxiv.org/abs/2602.13627}{{\ttfamily 2602.13627}}].

\bibitem{Lo:2026sum}
C.-Y.~Lo and X.~Wen, \emph{{Detecting Higher Berry Phase via Boundary Scattering}},  \href{https://arxiv.org/abs/2602.21301}{{\ttfamily 2602.21301}}.

\bibitem{Harder:2026csj}
S.~Harder, T.~Jacobson and Z.~Sun, \emph{{Tilts from 2-Groups}},  \href{https://arxiv.org/abs/2608.04248}{{\ttfamily 2608.04248}}.

\bibitem{Yao:2024ipk}
Y.~Yao and A.~Furusaki, \emph{{Modulating Hamiltonian approach to quantum many-body systems and crystalline topological phases protected by generalized magnetic translations}}, \href{https://doi.org/10.1103/PhysRevB.110.094410}{\emph{Phys. Rev. B} {\bfseries 110} (2024) 094410} [\href{https://arxiv.org/abs/2404.10621}{{\ttfamily 2404.10621}}].

\bibitem{Franchini_2017}
F.~Franchini, \emph{{An introduction to integrable techniques for one-dimensional quantum systems}}, vol.~940, Springer (2017), [\href{https://arxiv.org/abs/1609.02100}{{\ttfamily 1609.02100}}].

\bibitem{Oshikawa:1996dj}
M.~Oshikawa and I.~Affleck, \emph{{Boundary conformal field theory approach to the critical two-dimensional Ising model with a defect line}}, \href{https://doi.org/10.1016/S0550-3213(97)00219-8}{\emph{Nucl. Phys. B} {\bfseries 495} (1997) 533} [\href{https://arxiv.org/abs/cond-mat/9612187}{{\ttfamily cond-mat/9612187}}].

\bibitem{Quella:2006de}
T.~Quella, I.~Runkel and G.M.T.~Watts, \emph{{Reflection and transmission for conformal defects}}, \href{https://doi.org/10.1088/1126-6708/2007/04/095}{\emph{JHEP} {\bfseries 04} (2007) 095} [\href{https://arxiv.org/abs/hep-th/0611296}{{\ttfamily hep-th/0611296}}].

\bibitem{Davydov:2010rm}
A.~Davydov, L.~Kong and I.~Runkel, \emph{{Invertible Defects and Isomorphisms of Rational CFTs}}, \href{https://doi.org/10.4310/ATMP.2011.v15.n1.a2}{\emph{Adv. Theor. Math. Phys.} {\bfseries 15} (2011) 43} [\href{https://arxiv.org/abs/1004.4725}{{\ttfamily 1004.4725}}].

\bibitem{Fuchs:2007tx}
J.~Fuchs, M.R.~Gaberdiel, I.~Runkel and C.~Schweigert, \emph{{Topological defects for the free boson CFT}}, \href{https://doi.org/10.1088/1751-8113/40/37/016}{\emph{J. Phys. A} {\bfseries 40} (2007) 11403} [\href{https://arxiv.org/abs/0705.3129}{{\ttfamily 0705.3129}}].

\bibitem{Takhtajan:1982}
L.A.~Takhtajan, \emph{{The picture of low-lying excitations in the isotropic Heisenberg chain of arbitrary spins}}, \href{https://doi.org/10.1016/0375-9601(82)90764-2}{\emph{Phys. Lett. A} {\bfseries 87} (1982) 479}.

\bibitem{Babujian:1982}
H.M.~Babujian, \emph{{Exact solution of the one-dimensional isotropic Heisenberg chain with arbitrary spin S}}, \href{https://doi.org/10.1016/0375-9601(82)90403-0}{\emph{Phys. Lett. A} {\bfseries 90} (1982) 479}.

\bibitem{Alcaraz:1988TB}
F.C.~Alcaraz and M.J.~Martins, \emph{{Conformal anomaly and critical exponents of the spin-1 Takhtajan--Babujian model}}, \href{https://doi.org/10.1088/0305-4470/21/7/004}{\emph{J. Phys. A} {\bfseries 21} (1988) L381}.

\bibitem{Delmastro:2025ksn}
D.~Delmastro, A.~Sharon and Y.~Zheng, \emph{{Non-local conserved currents and continuous non-invertible symmetries}}, \href{https://doi.org/10.1007/JHEP11(2025)072}{\emph{JHEP} {\bfseries 11} (2025) 072} [\href{https://arxiv.org/abs/2507.22976}{{\ttfamily 2507.22976}}].

\bibitem{Ohyama:2026nvo}
S.~Ohyama, T.~Ando and R.~Thorngren, \emph{{Parameterized Families of Toric Code Phase: $em$-duality family and higher-order anyon pumping}},  \href{https://arxiv.org/abs/2605.03891}{{\ttfamily 2605.03891}}.

\bibitem{Inamura:2026hjl}
K.~Inamura and S.~Ohyama, \emph{{Generalized cluster states in 2+1d: Non-invertible symmetries, interfaces, and parameterized families}}, \href{https://doi.org/10.21468/scipostphys.21.3.078}{\emph{SciPost Phys.} {\bfseries 21} (2026) 078} [\href{https://arxiv.org/abs/2601.08615}{{\ttfamily 2601.08615}}].

\bibitem{Carey:2005qv}
A.L.~Carey and B.-L.~Wang, \emph{{Fusion of symmetric D-branes and Verlinde rings}}, \href{https://doi.org/10.1007/s00220-007-0399-8}{\emph{Commun. Math. Phys.} {\bfseries 277} (2008) 577} [\href{https://arxiv.org/abs/math-ph/0505040}{{\ttfamily math-ph/0505040}}].

\bibitem{May1999}
J.P.~May, \emph{A Concise Course in Algebraic Topology}, Chicago Lectures in Mathematics, University of Chicago Press, Chicago and London (1999).

\bibitem{Manjunath:2026ezp}
N.~Manjunath and D.V.~Else, \emph{{In search of diabolical critical points}},  \href{https://arxiv.org/abs/2601.10783}{{\ttfamily 2601.10783}}.

\bibitem{Cardy:1989ir}
J.L.~Cardy, \emph{{Boundary Conditions, Fusion Rules and the Verlinde Formula}}, \href{https://doi.org/10.1016/0550-3213(89)90521-X}{\emph{Nucl. Phys. B} {\bfseries 324} (1989) 581}.

\bibitem{Cardy:2004hm}
J.L.~Cardy, \emph{{Boundary conformal field theory}},  \href{https://arxiv.org/abs/hep-th/0411189}{{\ttfamily hep-th/0411189}}.

\bibitem{Cardy:1986gw}
J.L.~Cardy, \emph{{Effect of Boundary Conditions on the Operator Content of Two-Dimensional Conformally Invariant Theories}}, \href{https://doi.org/10.1016/0550-3213(86)90596-1}{\emph{Nucl. Phys. B} {\bfseries 275} (1986) 200}.

\bibitem{Affleck:1991tk}
I.~Affleck and A.W.W.~Ludwig, \emph{{Universal noninteger 'ground state degeneracy' in critical quantum systems}}, \href{https://doi.org/10.1103/PhysRevLett.67.161}{\emph{Phys. Rev. Lett.} {\bfseries 67} (1991) 161}.

\bibitem{Green:1995ga}
M.B.~Green and M.~Gutperle, \emph{{Symmetry breaking at enhanced symmetry points}}, \href{https://doi.org/10.1016/0550-3213(95)00608-7}{\emph{Nucl. Phys. B} {\bfseries 460} (1996) 77} [\href{https://arxiv.org/abs/hep-th/9509171}{{\ttfamily hep-th/9509171}}].

\bibitem{Recknagel:1997sb}
A.~Recknagel and V.~Schomerus, \emph{{D-branes in Gepner models}}, \href{https://doi.org/10.1016/S0550-3213(98)00468-4}{\emph{Nucl. Phys. B} {\bfseries 531} (1998) 185} [\href{https://arxiv.org/abs/hep-th/9712186}{{\ttfamily hep-th/9712186}}].

\bibitem{Recknagel_1999}
A.~Recknagel and V.~Schomerus, \emph{{Boundary deformation theory and moduli spaces of D-branes}}, \href{https://doi.org/10.1016/s0550-3213(99)00060-7}{\emph{Nuclear Physics B} {\bfseries 545} (1999) 233}.

\bibitem{Meineri:2019ycm}
M.~Meineri, J.~Penedones and A.~Rousset, \emph{{Colliders and conformal interfaces}}, \href{https://doi.org/10.1007/JHEP02(2020)138}{\emph{JHEP} {\bfseries 02} (2020) 138} [\href{https://arxiv.org/abs/1904.10974}{{\ttfamily 1904.10974}}].

\end{thebibliography}\endgroup

\end{document}